\documentclass[acmsmall,nonacm,screen]{acmart}

\usepackage{xspace}
\usepackage{booktabs}
\usepackage{tikz}
\usepackage{fontawesome5}
\usepackage{fancyvrb}
\usepackage[ruled,linesnumbered,vlined]{algorithm2e}
\usetikzlibrary{arrows.meta,fit,backgrounds,calc,positioning}
\usepackage{pgfplots}
\pgfplotsset{compat=1.18}
\usepgfplotslibrary{groupplots}
\usepackage{makecell}
\usepackage{wrapfig}
\usepackage{placeins}
\definecolor{rqblue}{HTML}{2A78D6}

\newcommand{\sysname}{SWE-Fuzz\xspace}

\usepackage[normalem]{ulem}

\SetFuncSty{textsc}
\newcommand{\proc}[1]{\textsc{#1}}
\newcommand{\fn}[1]{\mathit{#1}}
\newcommand{\prog}{\mathcal{P}}
\newcommand{\interface}{\mathcal{I}}
\newcommand{\module}{\mathcal{M}}
\newcommand{\testsuite}{\mathcal{T}}
\newcommand{\moddesc}{d_{\module}}
\newcommand{\Cov}{\fn{Cov}}
\newcommand{\Br}{\fn{Br}}
\newcommand{\branches}[1]{\Br(#1)}
\newcommand{\coverage}[2]{\Cov(#1, #2)}
\newcommand{\Pcov}{\prog_{\mathrm{cov}}}
\newcommand{\Pchk}{\prog_{\mathrm{chk}}}

\newcommand{\budget}{\mathcal{B}}
\newcommand{\rounds}{\mathcal{R}}
\newcommand{\threshold}{\varepsilon}
\newcommand{\patience}{k}
\newcommand{\unitmin}{u_{\min}}
\newcommand{\unitmax}{u_{\max}}
\newcommand{\notes}{N}
\newcommand{\transcripts}{S}
\newcommand{\transcript}{\sigma}
\newcommand{\roundidx}{r}
\newcommand{\unitvar}{u}
\newcommand{\testvar}{t}
\newcommand{\covtoolname}{coverage-gaps}
\newcommand{\probetoolname}{input-coverage}
\newcommand{\tgttoolname}{target-check}
\newcommand{\covtool}{\texttt{\covtoolname}\xspace}
\newcommand{\probetool}{\texttt{\probetoolname}\xspace}
\newcommand{\tgttool}{\texttt{\tgttoolname}\xspace}
\newcommand{\strat}[1]{\textcolor{black}{\textit{#1}}}
\newcommand{\chosencase}{\strat{chosen case}\xspace}\newcommand{\chosencases}{\strat{chosen cases}\xspace}\newcommand{\Chosencases}{\strat{Chosen cases}\xspace}
\newcommand{\formatbuilder}{\strat{format builder}\xspace}\newcommand{\formatbuilders}{\strat{format builders}\xspace}\newcommand{\Formatbuilders}{\strat{Format builders}\xspace}
\newcommand{\contentsweep}{\strat{content sweep}\xspace}\newcommand{\contentsweeps}{\strat{content sweeps}\xspace}\newcommand{\Contentsweeps}{\strat{Content sweeps}\xspace}
\newcommand{\argsweep}{\strat{argument sweep}\xspace}\newcommand{\argsweeps}{\strat{argument sweeps}\xspace}\newcommand{\Argsweeps}{\strat{Argument sweeps}\xspace}
\newcommand{\faultinj}{\strat{fault injection}\xspace}\newcommand{\Faultinj}{\strat{Fault injection}\xspace}
\newif\ifshowcomments \showcommentstrue
\definecolor{cmYihan}{HTML}{1F6FD1}
\definecolor{cmDoha}{HTML}{7B3FB8}
\definecolor{cmChenyuan}{HTML}{C25E00}
\definecolor{cmLingming}{HTML}{C8102E}

\newcommand{\rqref}[1]{\textbf{RQ#1}}
\makeatletter
\newcommand{\wrapclear}{\par\ifx\parshape\WF@fudgeparshape
  \ifnum\c@WF@wrappedlines>\@ne\vspace*{\numexpr\c@WF@wrappedlines-1\relax\baselineskip}\fi
  \global\c@WF@wrappedlines\z@\WF@finale\fi}
\makeatother
\newcommand{\rqsummary}[2]{\wrapclear\smallskip\noindent\fbox{\parbox{\dimexpr\linewidth-2\fboxsep-2\fboxrule}{%
  \textbf{\rqref{#1} Summary.} #2}}\par\smallskip}

\begin{document}

\title{SWE-Fuzz: Coding Agents Are Autonomous Software Fuzzers}

\author{Doha Nam}
\authornote{Both authors contributed equally to this research.}
\affiliation{%
  \institution{University of Illinois Urbana-Champaign}
  \city{Urbana}
  \state{IL}
  \country{USA}}
\email{dohanam2@illinois.edu}
\author{Yihan Yang}
\authornotemark[1]
\affiliation{%
  \institution{University of Illinois Urbana-Champaign}
  \city{Urbana}
  \state{IL}
  \country{USA}}
\email{yihany5@illinois.edu}
\author{Chenyuan Yang}
\affiliation{%
  \institution{University of Illinois Urbana-Champaign}
  \city{Urbana}
  \state{IL}
  \country{USA}}
\email{cy54@illinois.edu}
\author{Lingming Zhang}
\affiliation{%
  \institution{University of Illinois Urbana-Champaign}
  \city{Urbana}
  \state{IL}
  \country{USA}}
\email{lingming@illinois.edu}
\author{Yiling Lou}
\affiliation{%
  \institution{University of Illinois Urbana-Champaign}
  \city{Urbana}
  \state{IL}
  \country{USA}}
\email{yilingl@illinois.edu}

\begin{abstract}
Software has become a cornerstone of modern society, making it critical to identify software bugs before they reach production systems. Fuzzing is one of the most widely adopted and powerful approaches for bug detection and has been extensively studied in the literature. While Large Language Models (LLMs) and agents have shown promising results in fuzzing, most LLM-based and agentic fuzzers still either require customized fuzzing workflows or rely on traditional AFL-style fuzzing engines as an integral component. In this paper, we ask: \emph{how do modern coding agents perform on fully autonomous software fuzzing?} To this end, we build SWE-Fuzz, a simple fuzzing pipeline that directly leverages off-the-shelf coding agents (such as Codex CLI or Claude Code) for coverage-guided fuzzing. More specifically, given any module or program under test, SWE-Fuzz uses coding agents to autonomously explore additional code regions in successive rounds, guided by coverage feedback on a per-round basis. Then, once the coverage gains level off, SWE-Fuzz lets coding agents aim directly at the remaining hard-to-cover code regions in targeted sessions. We have evaluated SWE-Fuzz on key modules from 12 real-world software systems, including LLVM, GCC, PHP, SQLite, OpenSSL, and FFmpeg. The experimental results show that, surprisingly, the simple SWE-Fuzz substantially outperforms developer tests and all studied fuzzing techniques, including state-of-the-art traditional, LLM-based, and agentic ones.
 On whole programs with up to millions of lines of code (including GCC), SWE-Fuzz also covers 38.5\% more branches than the strongest baseline, developer tests accumulated over years. Beyond coverage, our fuzzing campaign has so far found 339 previously unknown bugs, with 126 reported, 120 confirmed by the maintainers, and 96 already fixed. Our study highlights the overlooked potential of fully autonomous fuzzing with coding agents, and we hope SWE-Fuzz will inspire future work in this critical direction.

\end{abstract}

\keywords{coding agents, test generation, branch coverage, fuzzing, LLMs}

\maketitle

\section{Introduction}
\label{sec:intro}
Bugs in software can interrupt daily work, expose private data or bring services to a halt. In widely deployed programs, a single bug can affect millions of users at once. For example, an out-of-bounds memory read in CrowdStrike's Falcon sensor crashed about 8.5 million Windows devices
in July 2024 after a routine content update exposed it~\cite{crowdstrike2024rca,weston2024}. Fuzzing is one of the most widely used ways to find such bugs before they reach users: it runs a
program on many automatically generated inputs and watches for crashes and other failures~\cite{afl,libfuzzer}.
A fuzzer can only find a bug in code that one of its inputs actually runs, so the code it covers bounds the bugs it can
find. Popular fuzzers such as AFL++~\cite{aflpp} and libFuzzer~\cite{libfuzzer} are therefore guided by code coverage, and new ones are compared by the coverage they achieve~\cite{klees2018,bohme2022,fuzzbench}. Beyond this shared goal, fuzzers differ mainly in how they build their
inputs.

Traditional fuzzers are commonly categorized as generation-based or mutation-based~\cite{manes2021}. The former encode the syntax and semantic rules of an input language, while the latter mutate seed inputs and keep those that reach new code. OSS-Fuzz runs such fuzzers continuously on the harnesses that each project provides~\cite{ossfuzz}. Both approaches require writing and maintaining a generator or a harness with seeds for each target, which can incur huge human effort~\cite{fudge,fuzzgen}. Moreover, because neither understands the code it tests, both often stall on code guarded by complex semantic conditions~\cite{driller,redqueen}.

As large language models (LLMs) have demonstrated strong code reasoning capabilities~\cite{swebench}, recent research has increasingly brought them into fuzzing. Early LLM-based fuzzers use them to directly generate or mutate test inputs~\cite{titanfuzz,fuzz4all,whitefox}, or to synthesize important components of fuzzer implementations (such as harnesses and generators)~\cite{g2fuzz,ossfuzzgen,promptfuzz}.
More recently, agents have taken on larger parts of fuzzing, from building and refining input generators and harnesses on their own to orchestrating whole fuzzing campaigns~\cite{gentoo,fuzzagent,seclabtaskflow}. At a larger scale, systems developed for DARPA's AI Cyber Challenge integrate LLM agents with traditional fuzzing engines~\cite{aixccsok,atlantis}. Despite these advances, most existing LLM-based and agentic fuzzers either require customized, predefined fuzzing workflows~\cite{fuzz4all,whitefox,gapforge,afuzz} or depend on traditional AFL-style fuzzing engines~\cite{pilot,locus}.

Meanwhile, modern coding agents such as Codex CLI~\cite{codexcli} and Claude Code~\cite{claudecode} have demonstrated strong capabilities in autonomously exploring, executing, and modifying code in large repositories~\cite{sweagent}. These capabilities naturally align with the iterative nature of fuzzing, which involves executing programs, analyzing feedback, and generating new inputs. We therefore ask an important question: \emph{how do modern coding agents perform on fully autonomous software fuzzing?}

To this end, we propose SWE-Fuzz, a simple fuzzing pipeline that provides off-the-shelf coding agents with only a coverage objective and feedback. Specifically, given any module or program under test, SWE-Fuzz relies only on coding agents to generate system-level tests (i.e., through the program's command-line interface) that cover as many branches of the target program as possible. During this process, the coding agent is free to explore the source code, identify coverage gaps, and devise its own strategies to reach uncovered branches, without following any prescribed input generation method. In this way, it reaches code that the developer tests and fuzzers in our study miss, such as a branch of PHP's tracing JIT behind 16 conditions across 11 nested calls (Section~\ref{sec:rq1-only}). While the idea is general, this paper focuses on a simple design that organizes this exploration in two modes. In coverage rounds, SWE-Fuzz runs one fresh session after another, each starting from the accumulated test suite and its feedback, until the coverage gains level off. In targeted sessions, it directly targets given hard-to-cover code regions, such as branches the rounds leave uncovered.

We conduct an extensive evaluation of SWE-Fuzz on 12 core modules from widely used, large-scale software systems across diverse domains, including GCC~\cite{gcc}, LLVM~\cite{llvm}, CPython~\cite{cpython}, PHP~\cite{php}, SQLite~\cite{sqlite}, and OpenSSL~\cite{openssl}. Despite its simplicity, SWE-Fuzz powered by GPT-6.1-Sol (Sol)~\cite{solcard} substantially outperforms developer tests and state-of-the-art traditional fuzzing baselines (i.e., OSS-Fuzz corpora~\cite{ossfuzz}, AFL++~\cite{aflpp}, and a fuzzer built for each module's input). It covers 85.5\% of the 12 modules' branches, against 64.8\% for the strongest baseline (the developer tests) and 74.2\% for all baselines combined. We also compare SWE-Fuzz with state-of-the-art LLM-based and agentic fuzzers on six representative modules, where it covers 83.3\% and substantially outperforms the strongest baseline, GitHub Security Lab's Taskflow~\cite{seclabtaskflow} (64.0\%). Across five repeated runs, every SWE-Fuzz run stays ahead of every fuzzer on every module. SWE-Fuzz also scales to the six whole programs that contain these modules (up to millions of lines of code, including GCC). With only three coverage rounds per module, it already covers 65.5\% of their branches, while the strongest baseline, developer tests accumulated over years, can only cover 47.3\%. Beyond coverage, replaying SWE-Fuzz's runs on builds with assertions and sanitizers exposes 339 previously unknown bugs in 25 important software systems. We have reported 126 of them, and maintainers have confirmed 120 and fixed 96. Overall, our findings demonstrate, to our knowledge for the first time, that modern coding agents are already powerful autonomous fuzzers and can substantially outperform developer tests and state-of-the-art fuzzers even without relying on traditional fuzzing engines or carefully engineered fuzzing workflows.
In summary, our key contributions are as follows:
\begin{itemize}
  \item \textbf{Agent-native fuzzing.} We propose SWE-Fuzz, a simple yet effective fuzzing pipeline that enables off-the-shelf coding agents to autonomously perform coverage-guided fuzzing without relying on traditional fuzzing engines or predefined input-generation strategies. Unlike earlier agentic fuzzers, it also needs no known bug or target site: the coding agent alone builds and runs every input toward a coverage goal. This opens a new direction for fully autonomous, agent-native fuzzing.

  \item \textbf{Extensive study.} We compared SWE-Fuzz with developer tests and state-of-the-art traditional, LLM-based, and agentic fuzzers on core modules of widely used software systems (such as GCC, CPython, SQLite, and OpenSSL). We also studied the impact of several experimental factors and applied SWE-Fuzz to whole programs with up to millions of lines of code. SWE-Fuzz substantially outperforms all the studied baselines in nearly every setting.

  \item \textbf{Real-world bug discovery.} We conducted a bug-hunting campaign across 25 important software systems spanning diverse application domains, from hardware design tools (Verilator~\cite{verilator}) and SMT solvers (cvc5~\cite{cvc5}) to multimedia (FFmpeg~\cite{ffmpeg}) and reverse engineering (radare2~\cite{radare2}). Replaying the runs of SWE-Fuzz with Sol, Claude Opus 5.5 (Opus)~\cite{anthropicopus55} and Claude Sonnet 5.5 (Sonnet)~\cite{anthropicsonnet55} on checking builds exposed 339 previously unknown bugs. We reported 126 of them, and maintainers have confirmed 120 and fixed 96.

  \item \textbf{Artifact.} We release SWE-Fuzz with its prompts, the final suites, the tables behind each result and the scripts that reprint them at \url{https://github.com/ise-uiuc/SWE-Fuzz}.
\end{itemize}

\section{Background and Related Work}
\label{sec:background}

\subsection{Coding Agents}
\label{sec:rw-agents}
A coding agent is a software system that combines a language model with tools through a control loop. It reads files, runs shell commands and edits code, using feedback from these actions to choose its next step~\cite{sweagent}. Developers
run such agents in their terminal, for example Codex CLI~\cite{codexcli} and Claude Code~\cite{claudecode}. Benchmarks often measure them by the real repository issues they resolve~\cite{swebench}.
Research on coding agents has explored improvements to the agent scaffold (i.e., the tools and control loop around the model).
SWE-agent designs an \emph{agent-computer interface} for repository navigation, code editing and test execution~\cite{sweagent}, and OpenHands provides an open platform in which agents write code, use a command line and browse the web~\cite{openhands}.
Inspired by software engineering research, AutoCodeRover searches the code by its program structure, such as classes and methods~\cite{autocoderover}, while
Agentless uses a fixed workflow of localization, repair and patch
validation~\cite{agentless}. Other work improves the model instead of the scaffold, for example with reinforcement learning on the issues and pull requests of open-source projects~\cite{swerl} or in multi-turn software engineering environments~\cite{cwm}. More recently, much research has focused on self-evolving coding agents, such as Live-SWE-agent~\cite{livesweagent}, Huxley-Gödel Machine~\cite{hgm} and Darwin Gödel Machine~\cite{dgm}.

While patching programs, coding agents can also generate tests to validate the correctness of their changes~\cite{swtbench,otter}. For example, Agentless~\cite{agentless} and SWE-agent~\cite{sweagent} incorporate issue-reproduction test generation into their issue-resolution workflows. SWT-Bench~\cite{swtbench} evaluates how well coding agents generate tests that reproduce real-world software issues. However, such studies have mainly focused on unit-level test generation, leaving the capabilities of coding agents to fuzz large-scale software systems through system-level tests largely unexplored. Although very recently ProgramBench~\cite{programbench} leverages agents to generate behavior tests, it mainly focuses on using the tests as oracles for agent solution validation rather than systematically investigating the agents' fuzzing performance through comparisons with state-of-the-art fuzzers or real-world bug finding. 

\subsection{Fuzzing}
\label{sec:rw-fuzzing}
Traditional fuzzers fall mainly into generation-based and mutation-based ones. Among generation-based ones, Csmith~\cite{csmith} and YARPGen~\cite{yarpgen2} build programs that follow a language's syntax and semantics to test compilers. NoREC~\cite{norec} and TLP~\cite{tlp} pair query generators with domain-specific oracles for database testing. Mutation-based ones instead mutate existing seed inputs, as GrayC does for C compilers~\cite{grayc} and AFLNet for stateful network protocols~\cite{aflnet}. There also exist general-purpose mutation-based fuzzers, including AFL++~\cite{aflpp} and libFuzzer~\cite{libfuzzer}.

Recent studies have explored leveraging LLMs and coding agents to enhance software fuzzing. Some approaches use LLMs to generate and modify test inputs directly~\cite{titanfuzz}. For example, Fuzz4All has LLMs generate and mutate test inputs across different programming languages~\cite{fuzz4all}, and WhiteFox uses them to derive precise test requirements from compiler source code~\cite{whitefox}. Other approaches have LLMs build fuzzing components, such as mutators~\cite{metamut,covrl}, protocol grammars~\cite{chatafl} and fuzz harnesses~\cite{promptfuzz,ossfuzzgen}. G2Fuzz, for example, synthesizes input generators for binary file formats whose outputs AFL++ then mutates~\cite{g2fuzz}. For command-line programs, ProphetFuzz~\cite{prophetfuzz} and PILOT~\cite{pilot} use an LLM to predict high-risk option combinations or write seeds for conventional CLI fuzzers. Directed fuzzing techniques use LLMs to steer test generation toward specific code locations~\cite{locus}, vulnerabilities~\cite{pbfuzz} or coverage gaps~\cite{gapforge}. More recently, Gentoo employs coding agents to construct input generators for predefined fuzz targets~\cite{gentoo}, while FuzzAgent~\cite{fuzzagent} and GitHub Security Lab's Taskflow~\cite{seclabtaskflow} use coding agents to build and refine harness-based fuzzing campaigns from runtime feedback. Big Sleep~\cite{bigsleep} and AFuzz~\cite{afuzz} use agents in place of a fuzzing engine to hunt for variants of known bugs. Given a previously fixed bug or a recent commit, they search the code for similar bugs and confirm each one with a proof-of-concept input. Most of these LLM-based and agentic fuzzers still follow a customized workflow or build on an AFL-style fuzzing engine. In contrast, SWE-Fuzz gives general-purpose coding agents only a coverage goal and investigates whether they can autonomously drive the end-to-end fuzzing process, including test input generation, program execution and feedback-guided refinement.

\section{Approach: SWE-Fuzz}
\label{sec:approach}

\begin{figure}[!hb]
\centering
\definecolor{ovblue}{HTML}{0072B2}\definecolor{ovorange}{HTML}{D55E00}\definecolor{ovgreen}{HTML}{009E73}%
\definecolor{ovgray}{HTML}{737373}\definecolor{ovart}{HTML}{8C8C8C}\definecolor{ovterm}{HTML}{333333}%
\definecolor{ovflow}{HTML}{333333}%
\definecolor{ovcovfill}{HTML}{DDEAF6}\definecolor{ovcovline}{HTML}{5B95C4}\definecolor{ovcovtab}{HTML}{B5D0E8}%
\definecolor{ovsubfill}{HTML}{F1F6FB}%
\definecolor{ovbugfill}{HTML}{FBE2D1}\definecolor{ovbugline}{HTML}{D98A5B}\definecolor{ovbugtab}{HTML}{F3BE9C}%
\definecolor{oviofill}{HTML}{FFF3C4}\definecolor{oviolin}{HTML}{3D3D3D}\definecolor{oviotab}{HTML}{F2D772}%
\definecolor{ovmiss}{HTML}{FADBC7}\definecolor{ovtaken}{HTML}{D2EEE3}%
\pgfdeclarelayer{ovframe}\pgfdeclarelayer{ovsub}\pgfdeclarelayer{ovback}\pgfsetlayers{background,ovframe,ovsub,ovback,main}%
\def\ovdocat#1#2#3#4{\path[draw=#3, fill=#4, line width=.5pt]
  ([shift={(#2,#2)}]#1.south west) -- ([shift={(#2,#2)}]#1.north west) -- ([shift={(#2-3,#2)}]#1.north east)
  -- ([shift={(#2,#2-3)}]#1.north east) -- ([shift={(#2,#2)}]#1.south east) -- cycle
  ([shift={(#2-3,#2)}]#1.north east) -- ([shift={(#2-3,#2-3)}]#1.north east) -- ([shift={(#2,#2-3)}]#1.north east);}%
\def\ovdoc#1#2{\begin{pgfonlayer}{ovback}\ovdocat{#1}{0}{#2}{white}\end{pgfonlayer}}%
\def\ovdocs#1{\begin{pgfonlayer}{ovback}\ovdocat{#1}{3}{ovflow}{white}\ovdocat{#1}{1.5}{ovflow}{white}%
  \ovdocat{#1}{0}{ovflow}{white}\end{pgfonlayer}}%
\def\ovframe#1#2#3#4{\begin{pgfonlayer}{ovframe}\path[fill=#1, draw=#2, line width=.7pt, rounded corners=3pt] #3 rectangle #4;\end{pgfonlayer}}%
\def\ovsub#1#2{\begin{pgfonlayer}{ovsub}\path[fill=ovsubfill, draw=ovcovline, line width=.6pt, rounded corners=2.5pt] #1 rectangle #2;\end{pgfonlayer}}%
\def\ovio#1#2{\begin{pgfonlayer}{ovframe}\path[fill=oviofill, draw=oviolin, line width=1pt] #1 rectangle #2;\end{pgfonlayer}}%
\begin{tikzpicture}[x=1pt, y=1pt, font=\scriptsize, inner sep=0pt, outer sep=0pt, line join=round,
  >={Stealth[length=3.4pt, width=3pt]},
  flow/.style={->, line width=.8pt, draw=ovflow},
  tab/.style={anchor=north west, font=\footnotesize, inner xsep=3pt, inner ysep=1.4pt, text height=6pt,
    text depth=1.8pt, rounded corners=2.5pt},
  hd/.style={anchor=north west, font=\scriptsize\bfseries, text height=5.4pt, text depth=1.6pt},
  txt/.style={font=\scriptsize, text height=5.2pt, text depth=1.6pt},
  note/.style={txt, font=\scriptsize\itshape},
  lines/.style={anchor=north west, align=left, inner xsep=2pt, inner ysep=2pt},
  tt/.style={font=\scriptsize\ttfamily},
  art/.style={draw=ovart, fill=white, line width=.5pt},
  bar/.style={tt, fill=ovterm, text=white, anchor=south west, align=left, inner xsep=2pt, text height=5.3pt,
    text depth=1.7pt, minimum height=8.5pt},
  codeline/.style={tt, anchor=north west, text width=38.5pt, inner xsep=1.5pt, inner ysep=.6pt, text height=5.3pt,
    text depth=1.7pt, draw=ovart, line width=.5pt},
]
\ovio{(.5,0)}{(50.5,-73)}
\node[tab, fill=oviotab] at (1,-.5) {\itshape input};
\node[hd] at (4,-13) {Program \textmd{\texttt{curl}}};
\node[hd] at (4,-21) {Interface \textmd{CLI}};
\node[hd] at (4,-29) {Module};
\node[tt, lines] (modf) at (4,-40.5) {http.c\\altsvc.c};
\ovdocs{modf}
\node[txt, anchor=north west] at (4,-62) {+ description};
\ovframe{ovcovfill}{ovcovline}{(56,0)}{(332.3,-73)}
\node[tab, fill=ovcovtab] at (56.35,-.35) {\textbf{Coverage} Sec.~\ref*{sec:rounds}--\ref*{sec:targeted}};
\ovsub{(59.5,-13)}{(216.5,-70)}
\ovsub{(244.5,-13)}{(328.8,-70)}
\node[note, anchor=base east] at (328.8,-7.75) {unit $\unitvar$: the missed branches of one function};
\node[hd] (crh) at (62.5,-14.5) {Coverage rounds};
\node[note, anchor=base west] at ([xshift=5pt]crh.base east) {restart until the gains level off};
\node[lines, art, font=\fontsize{7}{7.6}\selectfont] (crb) at (62.5,-32) {%
  \begin{tabular}{@{}l@{\hspace{3pt}}l@{}}
  \textit{prompt} & goal: raise branch coverage\\
                  & of the module\\
  \textit{tools}  & missed branches of the suite;\\
                  & branches one input takes
  \end{tabular}};
\path let \p1=(crb.north west), \p2=(crb.north east) in
  node[bar, text width={\x2-\x1-4pt}] at (crb.north west) {coding agent, round $\roundidx$};
\node[draw=ovflow, fill=white, line width=.6pt, rounded corners=2pt, font=\scriptsize\bfseries, inner xsep=1.6pt,
  inner ysep=1.5pt, text height=5.4pt, text depth=1.6pt] (acc) at (202,-45) {Accept};
\draw[flow] (crb.east |- acc.west) -- (acc.west);
\node[note, anchor=south] at ([xshift=-8.8pt, yshift=.5pt]acc.west) {tests};
\draw[flow, rounded corners=2pt] (acc.north) -- (acc.north |- 0,-27.75) -- (crb.east |- 0,-27.75);
\node[note, anchor=north] at (187,-28.6) {suite};
\node[lines, inner sep=0pt, font=\scriptsize\itshape, align=right, anchor=north east] at ([yshift=-1.8pt]acc.south east)
  {pass and start\\via interface};
\draw[flow, draw=ovblue] (216.5,-41.5) -- (244.5,-41.5);
\node[note, anchor=south] at (230.5,-40.6) {missed};
\node[note, anchor=north] at (230.5,-42.4) {branches};
\node[hd] at (247.5,-14.5) {Targeted sessions};
\begin{pgfonlayer}{ovback}
  \foreach \o in {3,1.5,0} \path[art] (247.5+\o,-26.5+\o) rectangle (323.8+\o,-60.5+\o);
\end{pgfonlayer}
\node[bar, text width=72.3pt] at (247.5,-35) {coding agent, unit $\unitvar$};
\node[codeline, fill=ovmiss] (t1) at (249.5,-36) {76 default:};
\node[txt, anchor=west] at ([xshift=2pt]t1.east) {\textcolor{ovorange}{\faCrosshairs}\,missed};
\draw[->, line width=.7pt, ovflow] ([xshift=10pt]t1.south west) -- ++(0,-7);
\node[note, anchor=west] at ([xshift=13pt, yshift=-3.5pt]t1.south west) {new test};
\node[codeline, fill=ovtaken] (t2) at ([yshift=-7pt]t1.south west) {76 default:};
\node[txt, anchor=west] at ([xshift=2pt]t2.east) {\textcolor{ovgreen}{\faCheck}\,taken};
\node[note, anchor=north west] at (247.5,-61.5) {or a note why unreachable};
\ovio{(337.8,0)}{(395.3,-73)}
\node[tab, fill=oviotab] at (338.3,-.5) {\itshape output};
\node[hd] at (341.3,-13) {Tests + coverage};
\draw[->, ovgray, line width=.6pt, >={Stealth[length=2.6pt, width=2.4pt]}] (343,-37) -- (343,-21);
\draw[->, ovgray, line width=.6pt, >={Stealth[length=2.6pt, width=2.4pt]}] (343,-37) -- (391,-37);
\draw[ovblue, line width=.9pt] (348,-34.3) -- (355,-30.1) -- (362,-28.2) -- (369,-27.4) -- (376,-26.9);
\draw[ovterm, line width=.9pt, dash pattern=on 1.6pt off 1.1pt] (376,-26.9) -- (384,-25);
\foreach \p in {(348,-34.3),(355,-30.1),(362,-28.2),(369,-27.4),(376,-26.9)} \fill[ovblue] \p circle (1.4pt);
\fill[ovterm] (384,-25) circle (1.6pt);
\node[lines, inner sep=0pt] at (341.3,-40) {coverage\\per round};
\node[lines, inner sep=0pt] at (341.3,-57) {notes on missed\\branches};
\draw[flow] (51,-38.3) -- (crb.west |- 0,-38.3);
\draw[flow, draw=ovblue] (328.8,-41.5) -- (337.3,-41.5);
\draw[ovorange, line width=.8pt] (325,-57.5) |- (80,-77.25);
\node[note, text=ovorange, fill=white, inner xsep=2pt] at (190,-77.25) {keep every session's transcript};
\ovframe{ovbugfill}{ovbugline}{(.35,-81.5)}{(395.3,-164.45)}
\node[tab, fill=ovbugtab] at (.7,-81.85) {\textbf{Bug finding} Sec.~\ref*{sec:bugfinding}};
\node[tt, lines] (tr) at (4,-97.5) {%
  \guilsinglright\ gen.py\ 7\ >\ f\\
  \guilsinglright\ curl\ -{}-alt-svc\ f\\
  \textcolor{ovorange}{Segmentation\ fault}\\
  \#\ skip\ seed\ 7};
\ovdocs{tr}
\draw[->, ovorange, line width=.8pt] (80,0 |- crb.south) |- ([xshift=3.6pt]tr.east |- 0,-104);
\node[txt, anchor=north west] at (4,-134.5) {transcripts};
\node[tt, lines] (fs) at (4,-151) {test\_*.py};
\ovdocs{fs}
\node[txt, anchor=west] (fsc) at ([xshift=6pt]fs.east) {final suite};
\node[hd] at (85,-83.85) {Recover};
\node[bar, anchor=north west] (rcb) at (85,-92.3) {model session};
\node[note, anchor=north west] at ([yshift=-.9pt]rcb.south west) {rebuilds failing runs};
\node[tt, lines] (rp) at (85,-110) {%
  07-altsvc-segv/\\
  \hspace*{5pt}input.txt\ {\rmfamily(seed 7)}\\
  \hspace*{5pt}cmd.txt\\
  \hspace*{5pt}source.txt};
\ovdoc{rp}{ovflow}
\begin{scope}[ovart, line width=.5pt]
  \draw ([shift={(3.8,-9.8)}]rp.north west) -- ([shift={(3.8,-29.4)}]rp.north west);
  \foreach \k in {1,2,3} \draw ([shift={(3.8,-5.4-8*\k)}]rp.north west) -- ++(2.6,0);
\end{scope}
\node[txt, anchor=north west] at ([yshift=-1pt]rp.south west) {reproducers};
\path (rp.east) ++(6,0) coordinate (rpx);
\node[hd] at (rpx |- 0,-83.85) {Replay};
\node[lines, inner sep=0pt, font=\scriptsize\itshape] (rpl) at (rpx |- 0,-92.3)
  {on checking build\\with assertions,\\ASan and UBSan};
\node[tt, lines, art, anchor=north west] (fl) at (rpx |- 0,-117) {%
  \begin{tabular}{@{}l@{\hspace{3pt}}c@{}}
  \textcolor{ovorange}{overflow} & \textcolor{ovorange}{\faTimes}\\
  \textcolor{ovorange}{assert} & \textcolor{ovorange}{\faTimes}
  \end{tabular}};
\node[txt, anchor=north west] at ([yshift=-2pt]fl.south west) {failures};
\draw[flow] ([xshift=3pt]fsc.east) -| ([xshift=-8pt]fl.south east);
\node[note, anchor=south west] at ([xshift=-5pt, yshift=2.5pt]fl.south east |- fsc.east) {the final suite's runs};
\path (rpl.east) ++(6,0) coordinate (tgx);
\node[tt, lines, fill=white, inner ysep=1.5pt] (tg) at (tgx |- 0,-100.8) {%
  altsvc.c:812\ \textbf{\textcolor{ovorange}{real}}\\
  altsvc.c:815\ \textbf{\textcolor{ovorange}{real}}\\
  url.c:140\ \ \ \ invalid\\
  {\rmfamily\dots}};
\draw[ovterm, line width=.6pt] (tg.north west) -- (tg.north east) (tg.south west) -- (tg.south east);
\node[bar] at (tg.north west) {model session};
\node[hd] at (tg.north west |- 0,-83.85) {Triage};
\node[note, anchor=north west] at ([yshift=-2pt]tg.south west) {one verdict per group};
\draw[flow] (74.5,-126.5) -- (rp.west |- 0,-126.5);
\draw[flow] (rp.east |- 0,-126.5) -- (fl.west |- 0,-126.5);
\draw[flow] (fl.east |- 0,-126.5) -- (tg.west |- 0,-126.5);
\node[hd] at (340.5,-83.85) {Real bugs};
\node[tt, lines, inner ysep=1.5pt, text=ovorange, text width=45pt] (rb) at (340.5,-100.8) {altsvc.c:812\\altsvc.c:815};
\ovdoc{rb}{ovorange}
\foreach \r in {0,1}
  \draw[->, ovorange, line width=.8pt] ([xshift=1pt, yshift=-5pt-8*\r]tg.north east) -- (rb.west |- 0,-105.8-8*\r);
\path let \p1=(tg.north east), \p2=(rb.west) in
  node[note, text=ovorange, anchor=south] at ({(\x1+1pt+\x2)/2},-104.8) {after our review};
\draw[->, line width=.8pt, ovorange] (344.5,-121.5) -- ++(0,-5.5);
\node[hd] at (340.5,-128) {Upstream};
\node[lines, inner sep=0pt, anchor=north west] at (340.5,-136.5) {%
  \textcolor{ovgreen}{\faCheck}\,latest version\\\textcolor{ovgreen}{\faCheck}\,no duplicate\\
  \textcolor{ovgreen}{\faCheck}\,project policy};
\end{tikzpicture}
\caption{Overview of \sysname (Algorithm~\ref{alg:swefuzz}).}
\label{fig:overview}
\end{figure}

A coverage-guided fuzzer~\cite{afl,libfuzzer} runs the program in a loop: it keeps each input that reaches a new branch and mutates these to make the next ones. SWE-Fuzz retains the coverage feedback but replaces the mutation with a general coding agent~\cite{sweagent}. Like a fuzzer, the agent gets a coverage goal, the program's public interface and this feedback. Much as a human tester does, it then picks code that the tests still miss, reads it and writes a test aimed at it. Earlier agentic systems such as Gentoo~\cite{gentoo}, FuzzAgent~\cite{fuzzagent} and Taskflow~\cite{seclabtaskflow} rely on traditional fuzzing engines to generate inputs. The agents prepare the generators, harnesses or seeds that the engines use. SWE-Fuzz runs no such engine. It generates inputs fully autonomously and runs the program on them.

While the overall idea of SWE-Fuzz is general, in this paper, we focus on a simple and efficient design. Figure~\ref{fig:overview} shows the three stages of SWE-Fuzz.
\emph{Coverage rounds} restart the agent in fresh sessions until the gains level off.
\emph{Targeted sessions} give each group of missed branches its own session.
\emph{Bug finding} replays the runs of the final suites on builds with extra checks. Because most of the agent's runs only explore and leave no test behind, it also replays the runs recovered from the session transcripts (failing runs and the agent's value sweeps). We first define the terms they share.

\subsection{Problem and Interface}
\label{sec:problem}

As shown in Algorithm~\ref{alg:swefuzz}, SWE-Fuzz tests one module of a program through one of its interfaces. A program $\prog$ exposes an interface $\interface$, such as its command line, through which a user gives it arguments, standard
input and files. A \emph{module} $\module$ is a set of closely related source files of $\prog$. A \emph{test} starts $\prog$ through $\interface$ and checks each run against an oracle~\cite{barr2015}:
an exact expected value taken from the source or from the specification of the input format. For a suite $\testsuite$,
$\coverage{\testsuite}{\module}$ is the fraction of $\module$'s branches~\cite{zhu1997} that some test in $\testsuite$ takes on an instrumented build
$\Pcov$. Given $\prog$, $\interface$, $\module$ and a short description $\moddesc$ of $\module$, SWE-Fuzz returns a suite $\testsuite$ that aims to
maximize $\coverage{\testsuite}{\module}$. It also returns notes on the branches it misses and the real bugs its runs expose. SWE-Fuzz's parameters are the budget $\budget$ of one session, the stop rule of the rounds ($\rounds$,
$\threshold$, $\patience$) and the size bounds of a targeted unit ($\unitmin$, $\unitmax$); Section~\ref{sec:impl} gives the values we use.

\begin{algorithm}[t]
\caption{SWE-Fuzz}
\label{alg:swefuzz}
\footnotesize
\DontPrintSemicolon
\SetKwFunction{Agent}{Agent}\SetKwFunction{Accept}{Accept}\SetKwFunction{Workspace}{Workspace}
\SetKwFunction{Partition}{Partition}\SetKwFunction{FindBugs}{FindBugs}
\SetKwFunction{Recover}{Recover}\SetKwFunction{Passes}{Passes}\SetKwFunction{Starts}{StartsThrough}
\KwIn{program $\prog$, interface $\interface$, module $\module$, description $\moddesc$; session budget $\budget$; at most $\rounds$ rounds, plateau
$\threshold$, patience $\patience$; unit bounds $\unitmin$, $\unitmax$}
\KwOut{suite $\testsuite$, notes $\notes$ on missed branches, real bugs}
$\testsuite \gets \emptyset$;\ $\notes \gets \emptyset$;\ $\transcripts \gets \emptyset$ \tcp*{$\transcripts$: transcripts of all sessions}
\For(\tcp*[f]{coverage rounds, Section~\ref{sec:rounds}}){$\roundidx \gets 1$ \KwTo $\rounds$}{
  $(\testsuite_{\roundidx}, \transcript) \gets$ \Agent{\Workspace{$\prog$, $\Pcov$, $\testsuite$}, $\fn{RoundPrompt}(\roundidx)$,
  $\fn{RoundTools}$, $\budget$} \tcp*{new tests $\testsuite_{\roundidx}$; transcript $\transcript$}
  $\testsuite \gets \testsuite \cup$ \Accept{$\testsuite_{\roundidx}$};\ $\transcripts \gets \transcripts \cup \{\transcript\}$\;
  \lIf{$\coverage{\testsuite}{\module}$ gained less than $\threshold$ in each of the last $\patience$ rounds}{\textbf{break}}
}
\ForEach(\tcp*[f]{targeted sessions, Section~\ref{sec:targeted}}){$\unitvar \in$ \Partition{$\fn{Missed}(\testsuite, \module)$, $\unitmin$, $\unitmax$}}{
  $(\testsuite_{\unitvar}, \notes_{\unitvar}, \transcript) \gets$ \Agent{\Workspace{$\prog$, $\Pcov$, $\testsuite$}, $\fn{TargetPrompt}(\unitvar)$,
  $\fn{TargetTools}$, $\budget$} \tcp*{$\notes_{\unitvar}$: unreachable or given-up targets, with reasons}
  $\testsuite \gets \testsuite \cup$ \Accept{$\testsuite_{\unitvar}$};\ $\notes \gets \notes \cup \notes_{\unitvar}$;\ $\transcripts \gets \transcripts \cup \{\transcript\}$\;
}
\KwRet{$\testsuite$, $\notes$, \FindBugs{$\testsuite \cup{}$\Recover{$\transcripts$}, $\Pchk$}} \tcp*{\textnormal{\proc{Recover}}: failing runs and the agent's sweeps, as tests; Section~\ref{sec:bugfinding}}
\BlankLine
\SetKwProg{Fn}{function}{:}{}
\Fn{\Accept{$\testsuite'$}}{
  \KwRet{$\{\, \testvar \in \testsuite' \mid$ \Passes{$\testvar$, $\Pcov$} $\wedge$ \Starts{$\testvar$, $\interface$} $\}$}\;
}
\end{algorithm}

\subsection{Coverage Rounds}
\label{sec:rounds}

A single long session stops short. In our early trials, an agent given a generous budget ended its session with a final message that no more branches could be covered. Yet a new session with the same prompt still covered new branches.
SWE-Fuzz thus works in rounds. Each round starts a fresh session with the tests accepted so far and the same prompt, where only the round number changes.

 Every session runs in an isolated workspace that holds the program's instrumented build and a read-only copy of its source. The agent writes only to its own test directory, the one thing that carries over between
sessions. The developer tests and version history are absent, and the network reaches only the model, so the agent cannot copy these tests.

\paragraph{Prompt and feedback} The prompt is the only instruction the agent receives (Figure~\ref{fig:prompt-round} shows it for one module). It comes from one template with seven parts, filled in for each module. \emph{Goal} and \emph{Scope} give the description $\moddesc$ and name the module's files. The score is the branch coverage of these files, whichever command, option or input reaches them. \emph{Interface} requires every test to start the program through a launcher for $\interface$ that we provide. \emph{Test rules} ask for exact expected values as oracles and make the suite grow by addition: a round adds new
files and may edit an earlier one only to repair a failing test. \emph{Feedback} describes the two tools that report coverage,
\emph{Budget} states the session budget $\budget$, and \emph{Rounds} sets the stop rule. This feedback follows the
two views a developer uses. A developer first reads a report on the whole suite to find what it misses, then
writes a test and checks which branches that test alone reaches. SWE-Fuzz provides one feedback tool for each view, so the agent can choose its next target and check whether a new test reaches that target.

\begin{figure}[t]
\centering
\definecolor{covA}{HTML}{1C5CAB}\definecolor{covL}{HTML}{EEF4FC}\definecolor{covM}{HTML}{9EC5F4}
\definecolor{muted}{HTML}{5F5E58}
\newcommand{\pfV}[1]{\textcolor{covA}{#1}}
\newcommand{\pfX}{\textcolor{muted}{[\ldots]}}
\newcommand{\pfRow}[4]{%
  \node[anchor=north west, inner xsep=0pt, inner ysep=2.4pt, text width=11.7cm, align=left,
        font=\fontsize{7}{8.3}\selectfont\sffamily] (#1) at ($(1.98,0 |- #2.south)+(0,-0.07)$) {\strut#4};
  \node[anchor=north west, inner xsep=0pt, inner ysep=2.4pt, align=left,
        font=\fontsize{7}{8.3}\selectfont\sffamily\bfseries, text=covA] at ($(0.2,0 |- #2.south)+(0,-0.07)$) {\strut#3};
  \def\pfArg{#2}\ifx\pfArg\pfTop\else
  \draw[covM, line width=0.4pt, dash pattern=on 1.6pt off 1.2pt] ($(0.12,0 |- #2.south)+(0,-0.035)$) --
    ($(13.78,0 |- #2.south)+(0,-0.035)$);\fi}
\def\pfTop{top}
\begin{tikzpicture}
\node[inner sep=0pt, minimum size=0pt] (top) at (0,0.03) {};
\pfRow{task}{top}{ Goal}{%
  Write pytest tests that run \pfV{\texttt{curl}} the way a user runs it. \textbf{The score is branch coverage of}
  \pfV{\texttt{lib/urlapi.c lib/http.c}} [\ldots\ \pfV{9} more files]; line coverage is secondary.}
\pfRow{scope}{task}{Scope}{%
  Only these files are scored \pfX: \pfV{the curl URL, HTTP/1 and cookie code: URL parsing and normalisation
  (\texttt{-{}-url-query}, \texttt{-{}-path-as-is}, \pfX), HTTP/1.x request building and response parsing
  (\texttt{-H}, \texttt{-X}, \pfX), \pfX}. \textbf{Any command, option or input of the program that reaches them
  counts.}}
\pfRow{cli}{scope}{Interface}{%
  \texttt{run\_cli(*args, stdin="", ...)} spawns the program \pfX\ and returns \texttt{CliResult(exit\_code,
  stdout, stderr)} \pfX. \textbf{Every test must start the program through \texttt{run\_cli}} \pfX; tests that never
  start it are deleted after the round.}
\pfRow{rules}{cli}{Test rules}{%
  Write only under \texttt{agent\_tests/.../}, in files named \texttt{test\_*.py}. This is round \pfV{1}: new tests
  go in \texttt{test\_r\pfV{1}\_*.py} \pfX. Tests only: \pfX\ the human test suite is not available. \pfX\
  \textbf{Assert exact values derived from the source or the format's specification} \pfX; a test that cannot fail
  does not count.}
\pfRow{fb}{rules}{Feedback}{%
  \texttt{\covtoolname} \pfX\ measures the suite on disk and \textbf{lists what it does not reach, per function,
  largest gaps first}. \texttt{\probetoolname{} run <command>} runs one command against the instrumented build \pfX;
  \texttt{\probetoolname{} show <file> <from>-<to>} then prints those source lines \textbf{marked executed or not, with each
  branch's taken / not-taken state}.}
\pfRow{budget}{fb}{Budget}{%
  This round ends after \textbf{100 tool calls or 2 hours}, whichever comes first \pfX. You are told when 15 and 5
  tool calls are left. A command is stopped after 10 minutes.}
\pfRow{stop}{budget}{Rounds}{%
  It is round \pfV{1} of at most 20; \textbf{the rounds stop early once the score gains less than 0.5 points in 2
  rounds in a row.} Stop when you have nothing more to add, with a one-paragraph summary \pfX.}
\coordinate (bot) at ($(stop.south)+(0,-0.04)$);
\begin{pgfonlayer}{background}
  \fill[white, rounded corners=4pt] (0,0.1) rectangle (13.9,0 |- bot);
  \fill[covL, rounded corners=4pt] (0,0.1) rectangle (1.82,0 |- bot);
  \fill[covL] (1.0,0.1) rectangle (1.82,0 |- bot);
  \draw[covM, line width=0.6pt, rounded corners=4pt] (0,0.1) rectangle (13.9,0 |- bot);
\end{pgfonlayer}
\end{tikzpicture}
\caption{The round prompt Sol received in round~1 on the curl HTTP module, abridged at \textnormal{[\ldots]}. Blue text is filled in per module and round, and bold marks the rule each part sets.}
\label{fig:prompt-round}
\end{figure}

\paragraph{Input generation}
Because the prompt sets the goal but not the strategy, the agent chooses for each module how to build its inputs.
For a text input, it may write a \chosencase out by hand. As illustrated in Figure~\ref{fig:examples}a, its SQLite test writes out one query that makes a virtual table's index planning fail and checks the exit code, the error message and the empty output. For a binary format it may write a \formatbuilder, a small encoder for the fields the code branches on, and sweep them. As Figure~\ref{fig:examples}b shows, its ImageMagick test encodes BMP headers in code and sweeps six header sizes against four color depths, 24 cases in a single test.

\begin{figure}[t]
\centering
\noindent{\scriptsize (a)}\par
\begin{Verbatim}[fontsize=\fontsize{6.5}{7.6}\selectfont, frame=single, framesep=1.5mm, rulecolor=\color{gray!60}]
# a chosen case (SQLite): the input written out
def test_virtual_best_index_failure(run_cli):
    r = run_cli(':memory:', stdin='SELECT * FROM generate_series;\n')
    assert r.exit_code == 1
    assert 'first argument to "generate_series()" missing or unusable' in r.stderr
    assert r.stdout == ''
\end{Verbatim}
\vspace{1.5mm}
\noindent{\scriptsize (b)}\par
\begin{Verbatim}[fontsize=\fontsize{6.5}{7.6}\selectfont, frame=single, framesep=1.5mm, rulecolor=\color{gray!60}]
# a format builder swept over two fields (ImageMagick)
def bmp(bits=8, compression=0, header_size=40, raster=None, topdown=False):
    [...] # header, palette, raster via struct.pack
@pytest.mark.parametrize("header_size", [12, 40, 64, 78, 108, 124])
@pytest.mark.parametrize("bits", [1, 4, 8, 24])
def test_bmp_header_versions(run_cli, tmp_path, header_size, bits):
    path = tmp_path / "header.bmp"
    path.write_bytes(bmp(bits=bits, header_size=header_size, raster=bytes(24 if bits == 24 else 8)))
    assert pixels(run_cli, path, tmp_path) == bytes(24)
\end{Verbatim}
\caption{Two abridged tests from the final suites: (a) a \chosencase for SQLite's text input and (b) a \formatbuilder for ImageMagick. The helper \texttt{pixels()} reads the image as raw RGB bytes through the command line.}
\label{fig:examples}
\end{figure}

\paragraph{Acceptance and stopping}
A round ends when the agent stops on its own or when it exhausts the budget $\budget$. The harness warns it shortly
before the end, so that it can finish its tests. \proc{Accept} then keeps the tests that pass and start the program
through $\interface$ (Algorithm~\ref{alg:swefuzz}, line~4). The kept
tests join the suite, whose branch coverage is the round's score. The rounds stop once the score gains less
than $\threshold$ in $\patience$ rounds in a row, or after $\rounds$ rounds.

\subsection{Targeted Sessions}
\label{sec:targeted}

The report on the whole suite lists the largest gaps first, so the rounds spend their budget on large functions and leave many small,
scattered gaps. Targeted sessions therefore aim at these gaps one group at a time, much as directed fuzzing steers
toward chosen targets~\cite{aflgo}. SWE-Fuzz forms these groups, or \emph{units}, from the missed branches
(\proc{Partition} in Algorithm~\ref{alg:swefuzz}). A unit holds the missed branches of one function. The small functions of one file are merged until a unit holds at least $\unitmin$ branches, and a function with more than $\unitmax$ is split. Both bounds give each session a focused task of a useful size. Each unit gets one session with budget $\budget$, the same workspace setup and the same acceptance rule. Units run one after another, and each starts with the tests accepted before it.

The prompt lists the unit's branches with their source lines (Figure~\ref{fig:prompt-tgt}). In place of the report on the whole suite, the agent gets a tool that runs its new tests and marks each target as taken
or not yet. The accepted tests stay in place, so the agent can reuse the code in them that builds inputs. Each target ends in
one of three outcomes: \emph{taken}; \emph{unreachable}, with the check in the code that prevents it; or \emph{given
up}, with what the agent tried. The prompt states that giving up is a legitimate answer, so that the agent does not
report a branch it could not manage as unreachable. Every branch the
targeted tests take is added to the suite's coverage.

\begin{figure}[t]
\centering
\definecolor{tgtA}{HTML}{0F7A5C}\definecolor{tgtL}{HTML}{E8F6F1}\definecolor{tgtM}{HTML}{8FD5BC}
\definecolor{muted}{HTML}{5F5E58}
\newcommand{\pfV}[1]{\textcolor{tgtA}{#1}}
\newcommand{\pfX}{\textcolor{muted}{[\ldots]}}
\newcommand{\pfRow}[4]{%
  \node[anchor=north west, inner xsep=0pt, inner ysep=2.4pt, text width=11.7cm, align=left,
        font=\fontsize{7}{8.3}\selectfont\sffamily] (#1) at ($(1.98,0 |- #2.south)+(0,-0.07)$) {\strut#4};
  \node[anchor=north west, inner xsep=0pt, inner ysep=2.4pt, align=left,
        font=\fontsize{7}{8.3}\selectfont\sffamily\bfseries, text=tgtA] at ($(0.2,0 |- #2.south)+(0,-0.07)$) {\strut#3};
  \def\pfArg{#2}\ifx\pfArg\pfTop\else
  \draw[tgtM, line width=0.4pt, dash pattern=on 1.6pt off 1.2pt] ($(0.12,0 |- #2.south)+(0,-0.035)$) --
    ($(13.78,0 |- #2.south)+(0,-0.035)$);\fi}
\def\pfTop{top}
\begin{tikzpicture}
\node[inner sep=0pt, minimum size=0pt] (top) at (0,0.03) {};
\pfRow{tgt}{top}{Targets}{%
  Make \pfV{\texttt{curl}} take specific branches with pytest tests that run it the way a user does. Target:
  \pfV{\texttt{lib/altsvc.c}, function \texttt{Curl\_alpnid2str()} (lines 67--77)}; \textbf{only these branches
  count}: \pfV{\texttt{lib/altsvc.c:69} branch\#3 \pfX: \texttt{switch(id) \{}}}
\pfRow{tests}{tgt}{Tests}{%
  Write tests only in \texttt{agent\_tests/.../test\_r0\_temp.py} \pfX. Existing \texttt{agent\_tests/.../test\_*.py} hold input
  builders you may import. \texttt{\tgttoolname} \pfX\ runs that file and \textbf{prints each target branch as
  taken / not yet}.}
\pfRow{outc}{tests}{Outcomes}{%
  Take as many targets as you can. \textbf{A branch that cannot be taken through the program's interface}: append
  \texttt{\pfV{lib/altsvc.c}:LINE\#n --- <the check that prevents it>} to \texttt{agent\_tests/.../unreachable.md}.
  \textbf{A branch you believe reachable but cannot manage} \pfX: append \texttt{\pfV{lib/altsvc.c}:LINE\#n --- unable:
  <what you tried ...>} to the same file.
  Giving up is a legitimate answer; do not dress it up as impossibility.}
\pfRow{rest}{outc}{The rest}{%
  \textcolor{muted}{[\texttt{run\_cli}, \texttt{\probetoolname}, the test rules and the budget lines are as in the round
  prompt.] Stop when every target is taken or recorded, with a one-paragraph summary.}}
\coordinate (bot) at ($(rest.south)+(0,-0.04)$);
\begin{pgfonlayer}{background}
  \fill[white, rounded corners=4pt] (0,0.1) rectangle (13.9,0 |- bot);
  \fill[tgtL, rounded corners=4pt] (0,0.1) rectangle (1.82,0 |- bot);
  \fill[tgtL] (1.0,0.1) rectangle (1.82,0 |- bot);
  \draw[tgtM, line width=0.6pt, rounded corners=4pt] (0,0.1) rectangle (13.9,0 |- bot);
\end{pgfonlayer}
\end{tikzpicture}

\caption{Sol's targeted prompt for one function of \texttt{lib/altsvc.c} in curl, marked as in Figure~\ref{fig:prompt-round} but with green text filled in per target.}
\label{fig:prompt-tgt}
\end{figure}

\subsection{Bug Finding}
\label{sec:bugfinding}

On its way to coverage, the agent probes options, sweeps values and feeds edge inputs. Most of these runs never become tests, yet they try inputs and options that the kept tests do not, so they may expose bugs the tests miss. To recover them, SWE-Fuzz keeps the transcript of every session, with each command and its output. A separate model session reads each transcript and rebuilds each run that failed unexpectedly, with its arguments and input. To catch failures the session missed, SWE-Fuzz also reruns the agent's generators and value sweeps on a build with extra checks.

Any oracle can judge these runs, so SWE-Fuzz is orthogonal to work on test oracle generation~\cite{barr2015,toga} and can be combined with it. SWE-Fuzz itself uses the oracles that projects already offer their developers. It replays the final suites and the recovered runs on a \emph{checking build} $\Pchk$, which turns on assertions and internal verifiers. As OSS-Fuzz does~\cite{ossfuzz}, most checking builds also add AddressSanitizer (ASan) and UndefinedBehaviorSanitizer (UBSan), which detect memory errors and undefined behavior~\cite{asan,ubsan}.

SWE-Fuzz groups the failing runs by message and failure site, a common first step in crash deduplication~\cite{vantonder2018,igor}. Another model session then triages each group: it checks whether the input is valid under the program's documented interface, reduces it and names the root cause. The agent's tests carry their own assertions, which can be wrong. Triage therefore counts a failed assertion as a wrong result only when the documentation, another mode of the program (such as the interpreter for a JIT) or an independent computation confirms the expected value. We then review the root causes that triage names and count each reproducing one as one real bug~\cite{klees2018}. Before we report a bug upstream, we check that it still fails on the latest version and that no issue or pull request addresses it. The project must also accept tool-assisted reports~\cite{curlai} and want bugs of this kind.

\section{Experimental Setup}
\label{sec:setup}

\subsection{Research Questions}
We answer the following research questions:
\begin{description}
  \item[\rqref{1}:] \textit{How does SWE-Fuzz compare with developer tests and traditional fuzzers, and why?}
  \item[\rqref{2}:] \textit{How does SWE-Fuzz compare with LLM-based and agentic fuzzers?}
  \item[\rqref{3}:] \textit{How do different experimental factors affect the performance of SWE-Fuzz?}
  \item[\rqref{4}:] \textit{How does SWE-Fuzz scale to whole programs with large codebases?}
  \item[\rqref{5}:] \textit{What real bugs does SWE-Fuzz find on its way to coverage?}
\end{description}

\subsection{Target Programs and Modules}
\label{sec:subjects}

We evaluate SWE-Fuzz where testing is already hard, in 12 mature C/C++ programs that human testers and fuzzers have
worked on for years (Table~\ref{tab:subjects}). All are widely used and actively maintained. Each of them is a long-standing fuzzing target: OSS-Fuzz includes 11 (all but GCC)~\cite{ossfuzz,ossfuzzprojects}, and each program has dedicated fuzzers. Their domains
differ widely, from two compilers and two interpreters to a database, a crypto library and six programs for
networks, version control or media. Whatever the domain, each ships a command-line tool, the agent's entry for testing it.

\begin{table}[t]
  \caption{The 12 modules, with the six representative ones marked $^*$. Branches and lines are counted by gcov.}
  \label{tab:subjects}
  \centering
  \footnotesize
  \setlength{\tabcolsep}{4pt}
  \begin{tabular}{@{}llrrlp{1.9cm}p{2.5cm}@{}}
    \toprule
    Program / module & Command & Branches & Lines & Domain & Checking build & Specialized fuzzer \tabularnewline
    \midrule
    \begin{tabular}[t]{@{}l@{}}GCC$^*$~\cite{gcc}\\vectorizer\end{tabular} & \texttt{cc1} & 24,637 & 26,691 & compiler & \raggedright internal checking & \raggedright YARPGen v2~\cite{yarpgen2} \tabularnewline
    \addlinespace[2pt]
    \begin{tabular}[t]{@{}l@{}}LLVM~\cite{llvm}\\SelectionDAG combiner\end{tabular} & \texttt{llc} & 19,576 & 17,910 & compiler & \raggedright assertions & \raggedright IRFuzzer~\cite{irfuzzer} \tabularnewline
    \addlinespace[5pt]
    \begin{tabular}[t]{@{}l@{}}CPython$^*$~\cite{cpython}\\front end\end{tabular} & \texttt{python} & 25,206 & 33,101 & interpreter & \raggedright debug, ASan, UBSan & \raggedright \texttt{fuzz\_\allowbreak pycompile} (built-in) \tabularnewline
    \addlinespace[2pt]
    \begin{tabular}[t]{@{}l@{}}PHP~\cite{php}\\JIT compiler\end{tabular} & \texttt{php} & 18,580 & 17,490 & interpreter & \raggedright debug, ASan, UBSan & \raggedright FlowFusion~\cite{flowfusion} \tabularnewline
    \addlinespace[5pt]
    \begin{tabular}[t]{@{}l@{}}SQLite$^*$~\cite{sqlite}\\query planner\end{tabular} & \texttt{sqlite3} & 6,614 & 8,779 & database & \raggedright debug, ASan, UBSan & \raggedright QPG in SQLancer~\cite{qpg} \tabularnewline
    \addlinespace[5pt]
    \begin{tabular}[t]{@{}l@{}}OpenSSL$^*$~\cite{openssl}\\ASN.1 and X.509\end{tabular} & \texttt{openssl} & 15,904 & 24,230 & \begin{tabular}[t]{@{}l@{}}crypto\\library\end{tabular} & \raggedright debug, ASan, UBSan & \raggedright \texttt{x509} (built-in) \tabularnewline
    \addlinespace[5pt]
    \begin{tabular}[t]{@{}l@{}}curl~\cite{curl}\\HTTP\end{tabular} & \texttt{curl} & 6,040 & 6,547 & HTTP client & \raggedright debug, ASan, UBSan & \raggedright SGFuzz~\cite{sgfuzz} \tabularnewline
    \addlinespace[2pt]
    \begin{tabular}[t]{@{}l@{}}nginx~\cite{nginx}\\HTTP core\end{tabular} & \texttt{nginx} & 8,999 & 13,906 & web server & \raggedright debug, ASan, UBSan & \raggedright \texttt{http\_\allowbreak request\_\allowbreak fuzzer} (built-in) \tabularnewline
    \addlinespace[2pt]
    \begin{tabular}[t]{@{}l@{}}Wireshark~\cite{wireshark}\\TLS, QUIC, HTTP/2\end{tabular} & \texttt{tshark} & 7,951 & 10,017 & \begin{tabular}[t]{@{}l@{}}packet\\analyzer\end{tabular} & \raggedright assertions, ASan, UBSan & \raggedright \texttt{fuzz-test.sh} (built-in) \tabularnewline
    \addlinespace[5pt]
    \begin{tabular}[t]{@{}l@{}}Git~\cite{git}\\pack files\end{tabular} & \texttt{git} & 6,578 & 11,165 & \begin{tabular}[t]{@{}l@{}}version\\control\end{tabular} & \raggedright ASan, UBSan & \raggedright \texttt{fuzz-pack-*} (built-in) \tabularnewline
    \addlinespace[5pt]
    \begin{tabular}[t]{@{}l@{}}FFmpeg$^*$~\cite{ffmpeg}\\H.264 decoder\end{tabular} & \texttt{ffmpeg} & 8,003 & 5,948 & media & \raggedright assertions, ASan, UBSan & \raggedright \texttt{target\_\allowbreak dec\_\allowbreak fuzzer} (built-in) \tabularnewline
    \addlinespace[2pt]
    \begin{tabular}[t]{@{}l@{}}ImageMagick$^*$~\cite{imagemagick}\\image coders\end{tabular} & \texttt{magick} & 14,753 & 12,810 & \begin{tabular}[t]{@{}l@{}}image\\processing\end{tabular} & \raggedright ASan, UBSan & \raggedright coder fuzzers (built-in) \tabularnewline
    \midrule
    Total & & 162,841 & 188,594 & & & \tabularnewline
    \bottomrule
  \end{tabular}
\end{table}

\subsubsection{Module Selection}
In each program we then select one core module, a set of closely related source files, such as a compiler pass or a video decoder. In the main evaluation, we test one module rather than
the whole program for two reasons. (1) Fuzzing in practice targets one component at a time: each fuzz harness feeds
one parser or API~\cite{libfuzzer,fudge}. This choice lets SWE-Fuzz and the fuzzers meet on the same code.
(2) The size of a typical module is compact enough for a session to explore and for us to measure after every round. Among a
program's core modules, we pick the one whose code changed most actively in the last 90 days, since most bugs that fuzzers
find come from recent changes~\cite{aflchurn}. The chosen modules hold 6,040 to 25,206 branches. Every agent and baseline
uses the same commit of each program, pinned in October 2026.

\subsubsection{Representative Modules}
For further detailed analyses (RQ2, RQ3 and RQ4), we pick six of the 12 modules to keep the token cost manageable. They represent both main kinds of input: three take a language (SQLite, CPython and GCC) and three take binary formats (FFmpeg, ImageMagick and OpenSSL). On them we compare SWE-Fuzz with the costly LLM-based and agentic fuzzers and study the impact of different experimental factors.

\subsubsection{Whole Programs}
\label{sec:setup-whole}
Although the main evaluation targets one module per program, SWE-Fuzz can also take a whole program as its target. To see how it scales, we run it on the six whole programs that contain the representative modules. We partition each program into functionally related modules. An author makes each partition with the help of a coding agent (Claude Code with Opus), and a script checks that it covers every file exactly once. As with the 12 modules, each one comes with a short description of its code and of the commands that reach it. The six programs yield 164 modules with a median of 13,070 branches and 2,525,120 in total.
\subsubsection{Bug-Finding Campaign}
\label{sec:setup-campaign}
To find real bugs, we run SWE-Fuzz on 25 important software systems detailed in RQ5.

\subsection{Models}
\label{sec:models}
SWE-Fuzz's main and default agent is Sol (\texttt{gpt-6.1-sol}) in Codex CLI~\cite{codexcli}, since it is among the leading models at a moderate
price~\cite{solcard,aasol}. For bug finding, the model steps (mining the transcripts and triaging the failures) use Sonnet (\texttt{claude-sonnet-5-5}).
To observe how the results change with the agent, we run seven other popular agent configurations on the six modules. Each pairs a model with the coding agent that its maker provides or recommends. Opus (\texttt{claude-\allowbreak opus-5-5})~\cite{anthropicopus55} and Sonnet (\texttt{claude-\allowbreak sonnet-5-5})~\cite{anthropicsonnet55} both run in Claude Code~\cite{claudecode}, Luna (\texttt{gpt-\allowbreak 6-luna})~\cite{lunapage} in Codex CLI and Grok (\texttt{grok-\allowbreak 4.7})~\cite{grok47page} in Grok Build. Kimi (\texttt{kimi-\allowbreak k3})~\cite{kimik3} runs in Kimi Code~\cite{kimicode}, and GLM (\texttt{glm-\allowbreak 5.3})~\cite{glm53card} and MiniMax (\texttt{minimax-\allowbreak m3})~\cite{minimaxm3page} run in Claude Code.
Every agent receives the same prompt (Figure~\ref{fig:prompt-round} shows it for curl) and works under the same round budget and stop rule as Sol, which the harness applies the same way in every tool. Reasoning effort is
high for all but Kimi (max). To control the token cost, the comparison across agents uses only the coverage rounds, not the costly targeted sessions.

\subsection{Implementation}
\label{sec:impl}

For every program, the interface $\interface$ is its command-line tool. The description $\moddesc$ is one sentence written from the module's source and is the same for every agent. Each test is a pytest file that starts the tool through \texttt{run\_cli}, a helper we provide that returns the exit code and output. The feedback tools wrap gcov~\cite{gcov}: \covtool lists the whole suite's missed branches per function, \probetool shows the branches one command takes, and \tgttool marks each target of a targeted session as taken or not yet.

\paragraph{Parameters}
A session's budget $\budget$ is 100 tool calls or two hours, whichever comes first, and the harness tells the agent when 15
and 5 tool calls are left. A single command is stopped after 10 minutes. The rounds stop once the score gains less than $\threshold = 0.5$ percentage points in $\patience =
2$ rounds in a row, or after $\rounds = 20$ rounds. Targeted units hold at most $\unitmax = 100$ missed branches, and at least $\unitmin = 40$ unless their file has fewer left. We chose $\unitmin$ in a pilot on the curl module. There, the tests for units of at least 40 nearby branches took 94\% as many branches as the tests for units of at least 10, at 60\% of the cost. The cap $\unitmax$ keeps each unit within a small part of the code, so that its session stays targeted. For the whole programs, each module runs only three coverage rounds and no targeted sessions, which keeps the cost of 164 modules manageable. Each module runs its rounds separately with Sol and the same prompt template, budget and tools as the 12 modules.

\paragraph{Builds and environment}
Every session of SWE-Fuzz runs in a Docker container from one pinned image (Ubuntu 22.04, GCC 11.4.0 with its gcov,
Python 3.12.14 for the harness), which also serves every coverage measurement. The container mounts the instrumented build and a read-only copy of the program's source, without the developer tests or the version history, and lets the network reach only the model's API. All runs use x86-64 Linux servers. Each fuzzer runs on one core, while SWE-Fuzz may use up to 16 cores to save wall-clock time, so we compare running time in CPU hours. Each program's checking build turns on the checks listed in Table~\ref{tab:subjects}.

\subsection{Baselines}
\label{sec:baselines}
We compare SWE-Fuzz with four baselines on all the 12 modules: the developer tests, the OSS-Fuzz corpus, AFL++ and the
specialized traditional fuzzer of each module. AFL++ is a leading general fuzzer that OSS-Fuzz also runs~\cite{aflpp}, whereas each specialized fuzzer is designed for its module's input to reach code that general fuzzers seldom exercise. In addition, we include recent state-of-the-art LLM-based fuzzers~\cite{fuzz4all,whitefox,g2fuzz} and the agentic fuzzer Taskflow~\cite{seclabtaskflow} as baselines on the six representative modules. All techniques are measured on the same instrumented build, and everything a baseline runs counts toward its coverage. The developer tests run the way each project runs them: besides the command-line tool, their unit tests also call the code directly. SWE-Fuzz and the other techniques built on LLMs and agents run only through the command-line tool.

\begin{itemize}
  \item \textbf{Developer tests.} The test suite that each project has grown over decades, taken at the same commit, unit tests included.
  \item \textbf{OSS-Fuzz corpus.} The inputs that OSS-Fuzz keeps for the module's fuzz harnesses, each run with the settings of its harness. GCC is not in OSS-Fuzz and has no corpus.
  \item \textbf{AFL++ for the module.} We give AFL++ coverage feedback from the module's files only, so it becomes a fuzzer for that module. It starts from the OSS-Fuzz corpus (on GCC, from the vectorizer's test programs) and runs for 24 hours on one core~\cite{klees2018}.
  \item \textbf{Specialized fuzzer per module.} Each module gets a fuzzer built for its kind of input (Table~\ref{tab:subjects}). Seven modules use the project's own built-in fuzzer, which OSS-Fuzz or the project's CI runs continuously. The other five use a state-of-the-art fuzzer from the literature that was evaluated on that program. Where both exist, we prefer the fuzzer from the literature. Either way, the specialized fuzzer runs for 24 hours on one core like AFL++.
  \item \textbf{LLM-based fuzzers.} Fuzz4All has an LLM write programs in a language and runs on SQLite, CPython and GCC. As a compiler, GCC also gets WhiteFox, which targets compiler optimizations. G2Fuzz has an LLM write generators for binary formats and runs on FFmpeg, ImageMagick and OpenSSL. Fuzz4All and WhiteFox were designed for a strong model paired with a weaker one (GPT-4 with StarCoder in their papers~\cite{fuzz4all,whitefox}). To match this setup, we run them with Sol and Luna. Like G2Fuzz, they also run with Sol alone. Each run lasts up to 24 hours on one core with up to \$100 for its models.
  \item \textbf{Agentic fuzzer.} GitHub Security Lab's Taskflow is a fixed sequence of LLM agents. They pick fuzz targets in the module, write and build libFuzzer harnesses for them and run AFL++ on each harness in rounds of growing length. Between rounds they improve harnesses and seeds from the coverage. We run its fuzzing taskflow as shipped and convert its saved inputs to command-line form. On Sol, OpenAI's safety filter refused the taskflow's first stage, which tells the agents to pick code that takes attacker-controlled bytes. We therefore run it with Opus (\texttt{claude-opus-5-5}) in Claude Code, for 24 hours of fuzzing on one core after its setup. Like the LLM-based fuzzers, it stops earlier if its model cost reaches \$100.
\end{itemize}

\subsection{Metrics}
\label{sec:metrics}
We measure the branch coverage of each module's files and the cost of each agent run at list price. We count a branch once even when its line is compiled into several function instances, and leave out the exception branches that gcov adds to calls. Each technique runs once per module except for the five repeated runs on the six representative modules. To compare the repeated runs, we use a two-sided Mann-Whitney U test and the Vargha-Delaney effect size $\hat{A}_{12}$~\cite{klees2018,fuzzbench}.

Beyond coverage, we also report real bug finding performance. We sort the bugs by kind and by the oracle that showed each, then trace how the agent's
runs exposed them. For the bugs we report upstream, we state three counts: reported, confirmed and fixed.

\section{Result Analysis}
\label{sec:results}

\subsection{\texorpdfstring{\rqref{1}: Coverage against Developer Tests and Traditional Fuzzers}{RQ1: Coverage against Developer Tests and Traditional Fuzzers}}
\label{sec:rq1}

\FloatBarrier

\subsubsection{Main Results} As shown in Table~\ref{tab:rq1}, with only a coverage goal and coverage feedback, SWE-Fuzz substantially outperforms every baseline on every module. Over the 12 modules, its tests cover 85.5\% of the branches, against 64.8\% for the best baseline, developer tests accumulated over years. Years of continuous fuzzing built the OSS-Fuzz corpus for 11 of the 12, yet on these 11 it covers 58.2\% of the branches and trails SWE-Fuzz on each. AFL++ and the specialized fuzzers stay at 53.3\% and 52.9\%. Even combining all baselines together only covers 74.2\%, 11.3 points below SWE-Fuzz. SWE-Fuzz's coverage rounds alone pass that union with 76.3\% and lead it on 10 of the 12 modules.
\begin{table}[t]
  \caption{Branch coverage (\%) per module, the highest in bold, with a dash where GCC has no OSS-Fuzz corpus, so its total covers 11 modules. The developer tests include their unit tests, while SWE-Fuzz runs through the command line only.}
  \label{tab:rq1}
  \centering
  \footnotesize
  \setlength{\tabcolsep}{5pt}
  \begin{tabular}{lrrrrrrr}
    \toprule
     & \multicolumn{5}{c}{Baselines} & \multicolumn{2}{c}{SWE-Fuzz} \\
    \cmidrule(lr){2-6}\cmidrule(lr){7-8}
    Program & \makecell[b]{\\Developer\\tests} & \makecell[b]{OSS-Fuzz\\corpus} & AFL++ & \makecell[b]{Specialized\\fuzzer}
      & \makecell[b]{All\\combined} & Rounds & \makecell[b]{Rounds\\+ targeted} \\
    \midrule
    GCC & 67.4 & -- & 59.1 & 56.4 & 68.8 & 70.4 & \textbf{80.5} \\
    LLVM & 76.0 & 61.5 & 62.1 & 58.8 & 79.4 & 72.0 & \textbf{88.8} \\
    CPython & 67.9 & 67.0 & 65.8 & 59.5 & 71.8 & 72.8 & \textbf{82.4} \\
    PHP & 74.8 & 73.2 & 60.9 & 79.4 & 80.2 & 77.5 & \textbf{85.6} \\
    SQLite & 96.0 & 81.8 & 84.4 & 69.4 & 97.0 & 97.1 & \textbf{98.8} \\
    OpenSSL & 57.4 & 35.5 & 24.5 & 25.3 & 64.7 & 65.8 & \textbf{80.6} \\
    curl & 57.3 & 63.2 & 37.6 & 45.2 & 72.5 & 73.8 & \textbf{80.0} \\
    nginx & 65.8 & 34.2 & 33.5 & 24.6 & 70.0 & 86.5 & \textbf{94.1} \\
    Wireshark & 56.2 & 39.0 & 68.1 & 63.3 & 73.9 & 88.5 & \textbf{92.2} \\
    Git & 81.4 & 5.3 & 4.6 & 3.8 & 81.6 & 89.1 & \textbf{93.6} \\
    FFmpeg & 60.4 & 73.2 & 72.1 & 70.9 & 73.9 & 76.3 & \textbf{78.7} \\
    ImageMagick & 24.3 & 72.7 & 39.5 & 43.5 & 73.6 & 80.3 & \textbf{87.9} \\
    \midrule All 12 & 64.8 & 58.2 & 53.3 & 52.9 & 74.2 & 76.3 & \textbf{85.5} \\
    \bottomrule
  \end{tabular}
\end{table}

Beyond the command line, the developer tests (the best baseline) additionally run through their unit tests. If we remove such extra entry points for a fairer comparison with SWE-Fuzz, the overall branch coverage of the developer tests drops from 64.8\% to 59.2\% over the 12 modules. The largest drops occur in programs whose tests partly run in-process: SQLite drops from 96.0\% to 41.9\%, ImageMagick from 24.3\% to 5.1\%, and OpenSSL from 57.4\% to 44.0\%. Restricted to the command line as SWE-Fuzz is, all baselines combined cover only 72.4\% (down from 74.2\%), making SWE-Fuzz’s advantage even more substantial.

\subsubsection{Test Generation Strategies}
All of Sol's tests come out of the same working loop. In the coverage rounds, Sol measures the suite, reads the code behind the reported gaps and writes a new file for them. It often checks that file alone against its targets before measuring again. The loop repeats about six times a round. Each new round opens by measuring the suite so far and reading the earlier files. In a targeted session, Sol first reads the code of its unit for about three tool calls. It then writes tests for the targets still open and checks them, about five times in all.

Sol builds the inputs of each module in the way the module's format needs. Table~\ref{tab:rq3-strategies} sorts the tests of Sol's suites into five test generation strategies by fixed rules over each test's code. Besides \chosencases and \formatbuilders, a \contentsweep runs the program on many values of its input and an \argsweep on many values of its options. \Faultinj runs it under limits such as little memory or a full disk. Unlike a typical fuzzer, Sol leaves no input to chance. Even code that generates a test's inputs enumerates them, so each test runs the same inputs every time. In both stages, \chosencases take the largest share of the branches, but which strategy leads on a module depends on its input format. On the binary formats of FFmpeg, Wireshark and ImageMagick, the round tests that use \formatbuilders take 85 to 97\% of the branches Sol reaches on these modules. On OpenSSL certificates and Git packs, Sol mixes \formatbuilders with \chosencases. Of the seven modules that read text, \chosencases lead the rounds on five (SQLite, PHP, CPython, curl and nginx) and \contentsweeps on the two compilers, LLVM and GCC.

The targeted sessions shift the mix: the shares of \faultinj and of \argsweeps grow the most compared with the rounds (Table~\ref{tab:rq3-strategies}). Among the 21,652 branches that no baseline reaches through the command line, the rounds rely most on \chosencases and \formatbuilders (30.5\% and 20.5\%). In the targeted sessions, \faultinj stands out instead, with its tests taking 25.8\% of these branches against 7.9\% in the rounds. Most of these tests (683 of 770) limit the program's memory, so that allocations fail and the code that handles them runs.

\begin{table}[tb]
  \caption{The test generation strategies in Sol's final suites, with each one's share of the branches Sol's tests reach and of those no baseline reaches through the command line. A branch counts once for each strategy whose tests reach it, so a column's shares can add up to more than 100\%.}
  \label{tab:rq3-strategies}
  \centering
  \footnotesize
  \setlength{\tabcolsep}{4.5pt}
  \begin{tabular}{l>{\raggedright\arraybackslash}p{2.3cm}rrrrrr}
    \toprule
     & & \multicolumn{2}{c}{Coverage rounds} & \multicolumn{2}{c}{Targeted sessions} & \multicolumn{2}{c}{\makecell{No baseline\\reaches (\%)}} \\
    \cmidrule(lr){3-4}\cmidrule(lr){5-6}\cmidrule(lr){7-8}
    Strategy & How the test makes its inputs & Tests & Branches (\%) & Tests & Branches (\%) & Rounds & Targeted \\
    \midrule
    \Chosencases& Spells out an input & 1,676 & 59.5 & 3,395 & 66.7 & 30.5 & 37.0 \\
    \Formatbuilders& Builds structured inputs in code & 1,252 & 38.9 & 1,603 & 32.3 & 20.5 & 19.9 \\
    \Contentsweeps& Varies the input & 346 & 39.0 & 1,120 & 45.1 & 13.7 & 21.4 \\
    \Argsweeps& Varies the options & 90 & 24.9 & 499 & 37.9 & 4.6 & 5.4 \\
    \Faultinj& Limits memory, disk or other resources & 84 & 17.0 & 770 & 33.4 & 7.9 & 25.8 \\
    \bottomrule
  \end{tabular}
\end{table}

\subsubsection{Branches Only SWE-Fuzz Reaches}\label{sec:rq1-only}
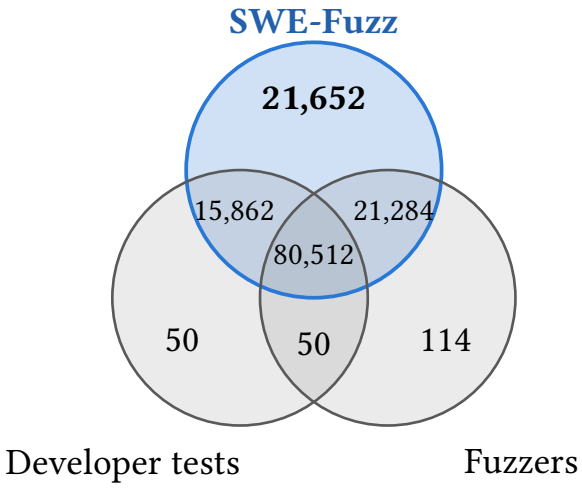
\begin{wrapfigure}{r}{0.40\linewidth}
  \centering
  \vspace{-0.9\baselineskip}
  \begin{tikzpicture}[font=\scriptsize, scale=0.66]
    \def\rr{1.28}
    \coordinate (S) at (0,0.72); \coordinate (H) at (-0.74,-0.56); \coordinate (Z) at (0.74,-0.56);
    \fill[rqblue, fill opacity=0.22] (S) circle (\rr);
    \fill[gray, fill opacity=0.16] (H) circle (\rr);
    \fill[gray, fill opacity=0.16] (Z) circle (\rr);
    \draw[rqblue, line width=0.7pt] (S) circle (\rr);
    \draw[gray!70!black, line width=0.5pt] (H) circle (\rr);
    \draw[gray!70!black, line width=0.5pt] (Z) circle (\rr);
    \node at (0,1.42) {\textbf{21,652}};
    \node at (-1.32,-0.98) {50};
    \node at (1.32,-0.98) {114};
    \node[font=\tiny] at (-0.80,0.30) {15,862};
    \node[font=\tiny] at (0.80,0.30) {21,284};
    \node at (0,-1.02) {50};
    \node[font=\tiny] at (0,-0.14) {80,512};
    \node[rqblue!80!black, font=\scriptsize\bfseries] at (0,2.22) {SWE-Fuzz};
    \node[anchor=north east, align=right] at (-0.55,-1.88) {Developer tests};
    \node[anchor=north west] at (1.32,-1.88) {Fuzzers};
  \end{tikzpicture}
  \vspace{-1.0\baselineskip}
  \caption{Branches of the 12 modules each technique reaches through the command line. The Fuzzers circle pools the \mbox{OSS-Fuzz} corpus, AFL++ and the specialized fuzzers.}
  \label{fig:rq3-venn}
  \vspace{-0.6\baselineskip}
\end{wrapfigure}
Through the command line, SWE-Fuzz reaches 21,652 branches that none of the four baselines does (Figure~\ref{fig:rq3-venn}), and 19,518 of them stay out of the baselines' reach even when everything the baselines run is counted. Sol often gets there by reading which input or option a branch depends on and setting it. Figure~\ref{fig:rq3-ip}a shows one such branch in
OpenSSL. The code prints the fields of a name in reverse order only when \texttt{-nameopt} asks for it, with \texttt{dn\_rev} or \texttt{RFC2253}. The developer tests never ask for either. AFL++ only runs \texttt{openssl x509} on a DER file, which prints no name at all. The inputs of the OSS-Fuzz corpus and the specialized fuzzer are made for OSS-Fuzz's \texttt{x509} harness, which prints names only with the default flags. In round 5, Sol built a four-field certificate request and checked its exact subject under six \texttt{-nameopt} combinations, one with \texttt{dn\_rev}.

Some of these branches need a sequence of runtime conditions rather than a single option. In PHP's tracing JIT (Figure~\ref{fig:rq3-ip}b), one branch frees floating-point constants when the JIT abandons a side trace that needs at least 512 exits. In a targeted session, Sol read the code that allocates exits and then built a test in three steps. The test first lets the JIT compile one path of a function and then makes that path's check fail, so that the JIT builds a side trace. A switch on that path grows from 492 to 512 cases, so the side trace reaches the exit limit and the JIT abandons it. The test thus reaches a branch behind 16 conditions across 11 nested calls below \texttt{php}'s \texttt{main}.

\begin{figure}[t]
\centering
\begin{minipage}{0.95\linewidth}
{\footnotesize(a) OpenSSL}\par\vspace{1pt}
\begin{Verbatim}[fontsize=\fontsize{6.5}{7.6}\selectfont, frame=single, framesep=1.5mm, rulecolor=\color{gray!60}]
/* crypto/asn1/a_strex.c, do_name_ex() */
for (i = 0; i < cnt; i++) {
    if (flags & XN_FLAG_DN_REV) /* the branch only SWE-Fuzz takes */
        ent = X509_NAME_get_entry(n, cnt - i - 1);
\end{Verbatim}
\vspace{1pt}
\begin{Verbatim}[fontsize=\fontsize{6.5}{7.6}\selectfont, frame=single, framesep=1.5mm, rulecolor=\color{gray!60}]
# Sol, round 5 (test_r5_names.py, abridged): DER request named OU=Team + CN=Alice, O=Example, 1.2.3.4=Value
("sep_comma_plus,nofname,dn_rev", "Value,Example,Alice+Team"), # takes the branch above
# each row runs: openssl req -inform DER -in csr.der -subject -noout -nameopt <options>
\end{Verbatim}
\vspace{4pt}
{\footnotesize(b) PHP}\par\vspace{1pt}
\begin{Verbatim}[fontsize=\fontsize{6.5}{7.6}\selectfont, frame=single, framesep=1.5mm, rulecolor=\color{gray!60}]
/* ext/opcache/jit/zend_jit_trace.c, zend_jit_compile_side_trace() */
} else if (t->exit_count >= ZEND_JIT_TRACE_MAX_EXITS || ...) { /* 512 */
...
    if (t->constants) { /* the branch only SWE-Fuzz takes */
        efree(t->constants);
    }
    ret = ZEND_JIT_TRACE_STOP_TOO_MANY_EXITS;
\end{Verbatim}
\vspace{1pt}
\begin{Verbatim}[fontsize=\fontsize{6.5}{7.6}\selectfont, frame=single, framesep=1.5mm, rulecolor=\color{gray!60}]
# Sol, targeted session (test_side_constants_near_maximum_exit_table, abridged)
function work($key, $a) {
    if ($GLOBALS['flag']) return [1]; # the path the JIT compiles first
    $v = 7.5; $w = 9.25; # floating-point constants at the exits
    switch ($key) { case 0:... case N-1:... default:... } # N = 492 to 512
    return [$label, $v + $a[0], $w + $a[1]];
}
$flag = true; for ($j = 0; $j < 200; $j++) work(0, [1, 2]); # compiled into a trace
$flag = false; for ($j = 0; $j < 200; $j++) work(0, [1, 2]); # its check fails: a side trace
\end{Verbatim}
\end{minipage}
\caption{Two branches only SWE-Fuzz reaches and Sol's tests that take them, both abridged: (a) OpenSSL's name printing and (b) PHP's tracing JIT.}
\label{fig:rq3-ip}
\end{figure}

\subsubsection{Reachable Branches SWE-Fuzz Misses}
SWE-Fuzz still misses 214 branches (0.1\% of all) that are reachable: some baseline reaches them through the command line. Using the notes of Sol's targeted sessions, we analyze why SWE-Fuzz misses them.
 Sol recorded 61 of them as unreachable, and for 32 of these its notes name an earlier check or a caller's contract that would rule the branch out. One example is OpenSSL's alternate certificate chains: Sol's note says that the command line always verifies trusted certificates first, while a developer test turns this order off through \texttt{openssl cmp}. Sol gave up on the other 153. On FFmpeg's direct prediction, for example, it tried only existing streams of frame pictures. It never built the field pictures or long-term references that direct prediction needs, which the corpus and the fuzzers supply.
Sol thus still records some reachable branches as unreachable and does not build every input a branch needs.

\rqsummary{1}{SWE-Fuzz covers 85.5\% of the branches for all the 12 modules, against 64.8\% for the strongest baseline, developer tests accumulated over years. Reading the code behind each gap, it reaches many branches no baseline does, yet it still misses some reachable ones.}

\subsection{\texorpdfstring{\rqref{2}: Coverage against LLM-Based and Agentic Fuzzers}{RQ2: Coverage against LLM-Based and Agentic Fuzzers}}
\label{sec:rq2}

As shown in Table~\ref{tab:rq2}, SWE-Fuzz covers more than every LLM-based fuzzer and Taskflow on each of the six representative modules. With Sol, its coverage rounds alone cover 74.1\% of their branches, and its targeted sessions raise this to 83.3\%. Run with Sol and Luna, Fuzz4All and WhiteFox stay at least 21 points below SWE-Fuzz's coverage rounds on every module they run on. Run with Sol alone, they do not close the gap and cover 1.2 points less than with Sol and Luna on average. G2Fuzz trails SWE-Fuzz's coverage rounds by 27.4 points on average.

\begin{table*}[t]
  \caption{Branch coverage (\%) on the six representative modules, the highest in bold, with model cost at list price in parentheses. The techniques built on LLMs and agents run through the command line only. A dash marks a technique that is not applicable to a module.}
  \label{tab:rq2}\label{tab:rq2-cost}
  \centering
  \footnotesize
  \setlength{\tabcolsep}{4pt}
  \begin{tabular}{lr@{\,}lr@{\,}lr@{\,}lr@{\,}lr@{\,}lr@{\,}lr@{\,}l}
    \toprule
    Technique & \multicolumn{2}{c}{GCC} & \multicolumn{2}{c}{CPython} & \multicolumn{2}{c}{SQLite} & \multicolumn{2}{c}{OpenSSL} & \multicolumn{2}{c}{FFmpeg} & \multicolumn{2}{c}{ImageMagick} & \multicolumn{2}{c}{All 6} \\
    \midrule
    AFL++ & 59.1 &  & 65.8 &  & 84.4 &  & 24.5 &  & 72.1 &  & 39.5 &  & 54.9 & \\
    Specialized fuzzer & 56.4 &  & 59.5 &  & 69.4 &  & 25.3 &  & 70.9 &  & 43.5 &  & 52.2 & \\
    \midrule
    Fuzz4All (Sol + Luna) & 47.9 & {\scriptsize(\$32)} & 51.3 & {\scriptsize(\$30)} & 69.8 & {\scriptsize(\$38)} & -- &  & -- &  & -- &  & -- & \\
    Fuzz4All (Sol) & 49.5 & {\scriptsize(\$100)} & 45.7 & {\scriptsize(\$100)} & 68.1 & {\scriptsize(\$100)} & -- &  & -- &  & -- &  & -- & \\
    WhiteFox (Sol + Luna) & 49.2 & {\scriptsize(\$13)} & -- &  & -- &  & -- &  & -- &  & -- &  & -- & \\
    WhiteFox (Sol) & 49.9 & {\scriptsize(\$100)} & -- &  & -- &  & -- &  & -- &  & -- &  & -- & \\
    G2Fuzz (Sol) & -- &  & -- &  & -- &  & 20.9 & {\scriptsize(\$2)} & 67.2 & {\scriptsize(\$4)} & 52.2 & {\scriptsize(\$7)} & -- & \\
    \midrule
    Taskflow (Opus) & 63.5 & {\scriptsize(\$100)} & 69.6 & {\scriptsize(\$56)} & 91.1 & {\scriptsize(\$100)} & 48.8 & {\scriptsize(\$88)} & 74.2 & {\scriptsize(\$100)} & 54.1 & {\scriptsize(\$97)} & 64.0 & {\scriptsize(\$541)} \\
    \midrule
    SWE-Fuzz (Opus), rounds & 73.3 & {\scriptsize(\$36)} & 70.8 & {\scriptsize(\$35)} & 98.2 & {\scriptsize(\$48)} & 67.3 & {\scriptsize(\$61)} & 76.6 & {\scriptsize(\$33)} & 76.4 & {\scriptsize(\$46)} & 74.1 & {\scriptsize(\$259)} \\
    SWE-Fuzz (Sol), rounds & 70.4 & {\scriptsize(\$16)} & 72.8 & {\scriptsize(\$15)} & 97.1 & {\scriptsize(\$19)} & 65.8 & {\scriptsize(\$26)} & 76.3 & {\scriptsize(\$20)} & 80.3 & {\scriptsize(\$29)} & 74.1 & {\scriptsize(\$126)} \\
    SWE-Fuzz (Sol), + targeted &\textbf{80.5} & {\scriptsize(\$170)} &\textbf{82.4} & {\scriptsize(\$152)} &\textbf{98.8} & {\scriptsize(\$28)} &\textbf{80.6} & {\scriptsize(\$172)} &\textbf{78.7} & {\scriptsize(\$38)} &\textbf{87.9} & {\scriptsize(\$69)} &\textbf{83.3} & {\scriptsize(\$629)} \\
    \bottomrule
  \end{tabular}
\end{table*}

Like SWE-Fuzz, Taskflow hands the fuzzing to LLM agents. It is
the strongest fuzzer in Table~\ref{tab:rq2}, ahead of AFL++, the specialized fuzzers and the LLM-based fuzzers on all six
modules. Yet it stays below even SWE-Fuzz's coverage rounds on all six and
costs more than those rounds on each. The comparison also holds with the same model: with Opus, SWE-Fuzz's coverage rounds cover the same 74.1\% against Taskflow's 64.0\% at less than half its cost (\$259 against \$541). This suggests that a strong model gains more coverage per dollar when it autonomously writes the inputs
toward a coverage goal than when it prepares harnesses and seeds for traditional fuzzing engines.

Besides the model cost in Table~\ref{tab:rq2}, the techniques differ in running time. Each baseline run had a full day on one core, but the runs that used up their \$100 model budget stopped earlier. Fuzz4All and WhiteFox with Sol alone did so after 6.5 hours on average, and Taskflow after 16.7 hours on the three modules where it hit the budget, while it used the full day on the other three. SWE-Fuzz's coverage rounds took only 8.7 CPU hours per module on average (at most 19.6), so they lead while using about a third of a baseline's full day. Its targeted sessions add 19.1 CPU hours per module on average for the further 9.2 points.

\rqsummary{2}{SWE-Fuzz outperforms every LLM-based fuzzer and the agentic fuzzer Taskflow on all six modules (83.3\% overall). With the model Taskflow uses, writing inputs toward a coverage goal yields more coverage per dollar than preparing harnesses for traditional fuzzing engines.}

\subsection{\texorpdfstring{\rqref{3}: Impact of Experimental Factors}{RQ3: Impact of Experimental Factors}}
\label{sec:rq3}

Several factors may change how much SWE-Fuzz covers: the randomness of its runs, its two coverage stages, the coding agent inside it, and its feedback tools. The first decides how far one run can be trusted, and the other three are choices that a user of SWE-Fuzz makes.

\subsubsection{Repeated Runs}
\begin{figure}[t]
\centering
\begin{tikzpicture}
\begin{groupplot}[group style={group size=3 by 2, horizontal sep=0.8cm, vertical sep=0.8cm, yticklabels at=edge left, xticklabels at=edge bottom},
  scale only axis, width=2.75cm, y dir=reverse, ytick style={draw=none}, clip=false, xmin=20, xmax=100, xtick={20,40,60,80,100},
  tick label style={font=\scriptsize}, title style={font=\scriptsize\bfseries, yshift=-0.9ex},
  xmajorgrids, grid style={gray!20}, axis x line*=bottom, axis y line*=left]
\nextgroupplot[title={GCC}, height=2.38cm, ymin=0.45, ymax=7.55, ytick={1,2,3,4,5,6,7}, yticklabels={{AFL++},{Specialized fuzzer},{Fuzz4All (Sol + Luna)},{WhiteFox (Sol + Luna)},{Taskflow (Opus)},{SWE-Fuzz (Sol), rounds},{SWE-Fuzz (Sol), + targeted}}]
\node[anchor=west, font=\scriptsize\itshape, inner sep=1.5pt] at (axis cs:100.00,0.05) {mean};
\draw[gray!55, densely dashed, line width=0.3pt] (axis cs:20,5.50) -- (axis cs:100,5.50);
\addplot[only marks, mark=*, mark size=1.3pt, mark options={fill=brown!25, draw=brown!60!black, line width=0.3pt}] coordinates {(59.10,0.82) (59.16,0.91) (58.85,1.00) (58.96,1.09) (58.91,1.18)};
\addplot[black, line width=0.8pt] coordinates {(59.00,0.54) (59.00,1.46)};
\node[anchor=west, font=\scriptsize, inner sep=1.5pt] at (axis cs:100.00,1.00) {59.0};
\addplot[only marks, mark=*, mark size=1.3pt, mark options={fill=brown!60, draw=brown!70!black, line width=0.3pt}] coordinates {(56.14,1.82) (56.72,1.91) (56.10,2.00) (57.06,2.09) (56.90,2.18)};
\addplot[black, line width=0.8pt] coordinates {(56.58,1.54) (56.58,2.46)};
\node[anchor=west, font=\scriptsize, inner sep=1.5pt] at (axis cs:100.00,2.00) {56.6};
\addplot[only marks, mark=*, mark size=1.3pt, mark options={fill=teal!20, draw=teal!70!black, line width=0.3pt}] coordinates {(47.91,2.82) (45.30,2.91) (45.07,3.00) (47.94,3.09) (46.56,3.18)};
\addplot[black, line width=0.8pt] coordinates {(46.56,2.54) (46.56,3.46)};
\node[anchor=west, font=\scriptsize, inner sep=1.5pt] at (axis cs:100.00,3.00) {46.6};
\addplot[only marks, mark=*, mark size=1.3pt, mark options={fill=teal!50, draw=teal!70!black, line width=0.3pt}] coordinates {(49.18,3.82) (47.42,3.91) (47.24,4.00) (50.56,4.09) (48.87,4.18)};
\addplot[black, line width=0.8pt] coordinates {(48.65,3.54) (48.65,4.46)};
\node[anchor=west, font=\scriptsize, inner sep=1.5pt] at (axis cs:100.00,4.00) {48.7};
\addplot[only marks, mark=*, mark size=1.3pt, mark options={fill=black!20, draw=black!50, line width=0.3pt}] coordinates {(63.53,4.82) (63.30,4.91) (63.01,5.00) (59.89,5.09) (63.19,5.18)};
\addplot[black, line width=0.8pt] coordinates {(62.58,4.54) (62.58,5.46)};
\node[anchor=west, font=\scriptsize, inner sep=1.5pt] at (axis cs:100.00,5.00) {62.6};
\addplot[only marks, mark=*, mark size=1.3pt, mark options={fill=blue!55, draw=blue!70, line width=0.3pt}] coordinates {(70.35,5.82) (70.39,5.91) (69.42,6.00) (69.65,6.09) (69.17,6.18)};
\addplot[black, line width=0.8pt] coordinates {(69.80,5.54) (69.80,6.46)};
\node[anchor=west, font=\scriptsize, inner sep=1.5pt] at (axis cs:100.00,6.00) {69.8};
\addplot[only marks, mark=*, mark size=1.3pt, mark options={fill=blue!85!black, draw=blue!90!black, line width=0.3pt}] coordinates {(80.55,6.82) (80.48,6.91) (80.41,7.00) (80.54,7.09) (80.38,7.18)};
\addplot[black, line width=0.8pt] coordinates {(80.47,6.54) (80.47,7.46)};
\node[anchor=west, font=\scriptsize, inner sep=1.5pt] at (axis cs:100.00,7.00) {80.5};
\nextgroupplot[title={CPython}, height=2.38cm, ymin=0.45, ymax=7.55, ytick={1,2,3,4,5,6,7}, yticklabels={}]
\node[anchor=west, font=\scriptsize\itshape, inner sep=1.5pt] at (axis cs:100.00,0.05) {mean};
\draw[gray!55, densely dashed, line width=0.3pt] (axis cs:20,5.50) -- (axis cs:100,5.50);
\addplot[only marks, mark=*, mark size=1.3pt, mark options={fill=brown!25, draw=brown!60!black, line width=0.3pt}] coordinates {(65.83,0.82) (65.78,0.91) (65.79,1.00) (65.74,1.09) (65.83,1.18)};
\addplot[black, line width=0.8pt] coordinates {(65.79,0.54) (65.79,1.46)};
\node[anchor=west, font=\scriptsize, inner sep=1.5pt] at (axis cs:100.00,1.00) {65.8};
\addplot[only marks, mark=*, mark size=1.3pt, mark options={fill=brown!60, draw=brown!70!black, line width=0.3pt}] coordinates {(59.52,1.82) (58.66,1.91) (59.29,2.00) (59.49,2.09) (58.77,2.18)};
\addplot[black, line width=0.8pt] coordinates {(59.15,1.54) (59.15,2.46)};
\node[anchor=west, font=\scriptsize, inner sep=1.5pt] at (axis cs:100.00,2.00) {59.1};
\addplot[only marks, mark=*, mark size=1.3pt, mark options={fill=teal!20, draw=teal!70!black, line width=0.3pt}] coordinates {(51.30,2.82) (49.70,2.91) (51.19,3.00) (52.39,3.09) (50.60,3.18)};
\addplot[black, line width=0.8pt] coordinates {(51.04,2.54) (51.04,3.46)};
\node[anchor=west, font=\scriptsize, inner sep=1.5pt] at (axis cs:100.00,3.00) {51.0};
\node[anchor=west, font=\scriptsize, inner sep=1.5pt] at (axis cs:100,4) {--};
\addplot[only marks, mark=*, mark size=1.3pt, mark options={fill=black!20, draw=black!50, line width=0.3pt}] coordinates {(69.59,4.82) (69.15,4.91) (69.71,5.00) (69.81,5.09) (69.29,5.18)};
\addplot[black, line width=0.8pt] coordinates {(69.51,4.54) (69.51,5.46)};
\node[anchor=west, font=\scriptsize, inner sep=1.5pt] at (axis cs:100.00,5.00) {69.5};
\addplot[only marks, mark=*, mark size=1.3pt, mark options={fill=blue!55, draw=blue!70, line width=0.3pt}] coordinates {(72.81,5.82) (73.76,5.91) (76.29,6.00) (71.87,6.09) (75.97,6.18)};
\addplot[black, line width=0.8pt] coordinates {(74.14,5.54) (74.14,6.46)};
\node[anchor=west, font=\scriptsize, inner sep=1.5pt] at (axis cs:100.00,6.00) {74.1};
\addplot[only marks, mark=*, mark size=1.3pt, mark options={fill=blue!85!black, draw=blue!90!black, line width=0.3pt}] coordinates {(82.39,6.82) (82.81,6.91) (82.82,7.00) (82.38,7.09) (82.83,7.18)};
\addplot[black, line width=0.8pt] coordinates {(82.65,6.54) (82.65,7.46)};
\node[anchor=west, font=\scriptsize, inner sep=1.5pt] at (axis cs:100.00,7.00) {82.6};
\nextgroupplot[title={SQLite}, height=2.38cm, ymin=0.45, ymax=7.55, ytick={1,2,3,4,5,6,7}, yticklabels={}]
\node[anchor=west, font=\scriptsize\itshape, inner sep=1.5pt] at (axis cs:100.00,0.05) {mean};
\draw[gray!55, densely dashed, line width=0.3pt] (axis cs:20,5.50) -- (axis cs:100,5.50);
\addplot[only marks, mark=*, mark size=1.3pt, mark options={fill=brown!25, draw=brown!60!black, line width=0.3pt}] coordinates {(84.40,0.82) (84.14,0.91) (83.76,1.00) (83.91,1.09) (83.87,1.18)};
\addplot[black, line width=0.8pt] coordinates {(84.02,0.54) (84.02,1.46)};
\node[anchor=west, font=\scriptsize, inner sep=1.5pt] at (axis cs:100.00,1.00) {84.0};
\addplot[only marks, mark=*, mark size=1.3pt, mark options={fill=brown!60, draw=brown!70!black, line width=0.3pt}] coordinates {(69.35,1.82) (67.40,1.91) (57.42,2.00) (62.78,2.09) (59.80,2.18)};
\addplot[black, line width=0.8pt] coordinates {(63.35,1.54) (63.35,2.46)};
\node[anchor=west, font=\scriptsize, inner sep=1.5pt] at (axis cs:100.00,2.00) {63.4};
\addplot[only marks, mark=*, mark size=1.3pt, mark options={fill=teal!20, draw=teal!70!black, line width=0.3pt}] coordinates {(69.76,2.82) (67.34,2.91) (69.55,3.00) (71.29,3.09) (69.17,3.18)};
\addplot[black, line width=0.8pt] coordinates {(69.42,2.54) (69.42,3.46)};
\node[anchor=west, font=\scriptsize, inner sep=1.5pt] at (axis cs:100.00,3.00) {69.4};
\node[anchor=west, font=\scriptsize, inner sep=1.5pt] at (axis cs:100,4) {--};
\addplot[only marks, mark=*, mark size=1.3pt, mark options={fill=black!20, draw=black!50, line width=0.3pt}] coordinates {(91.06,4.82) (90.58,4.91) (90.60,5.00) (90.35,5.09) (90.05,5.18)};
\addplot[black, line width=0.8pt] coordinates {(90.53,4.54) (90.53,5.46)};
\node[anchor=west, font=\scriptsize, inner sep=1.5pt] at (axis cs:100.00,5.00) {90.5};
\addplot[only marks, mark=*, mark size=1.3pt, mark options={fill=blue!55, draw=blue!70, line width=0.3pt}] coordinates {(97.10,5.82) (97.60,5.91) (97.05,6.00) (96.76,6.09) (97.51,6.18)};
\addplot[black, line width=0.8pt] coordinates {(97.20,5.54) (97.20,6.46)};
\node[anchor=west, font=\scriptsize, inner sep=1.5pt] at (axis cs:100.00,6.00) {97.2};
\addplot[only marks, mark=*, mark size=1.3pt, mark options={fill=blue!85!black, draw=blue!90!black, line width=0.3pt}] coordinates {(98.84,6.82) (98.81,6.91) (98.78,7.00) (98.79,7.09) (98.75,7.18)};
\addplot[black, line width=0.8pt] coordinates {(98.79,6.54) (98.79,7.46)};
\node[anchor=west, font=\scriptsize, inner sep=1.5pt] at (axis cs:100.00,7.00) {98.8};
\nextgroupplot[title={OpenSSL}, height=2.04cm, ymin=0.45, ymax=6.55, ytick={1,2,3,4,5,6}, yticklabels={{AFL++},{Specialized fuzzer},{G2Fuzz (Sol)},{Taskflow (Opus)},{SWE-Fuzz (Sol), rounds},{SWE-Fuzz (Sol), + targeted}}, xlabel={Branch coverage (\%)}, xlabel style={font=\scriptsize}]
\node[anchor=west, font=\scriptsize\itshape, inner sep=1.5pt] at (axis cs:100.00,0.05) {mean};
\draw[gray!55, densely dashed, line width=0.3pt] (axis cs:20,4.50) -- (axis cs:100,4.50);
\addplot[only marks, mark=*, mark size=1.3pt, mark options={fill=brown!25, draw=brown!60!black, line width=0.3pt}] coordinates {(24.55,0.82) (24.52,0.91) (24.54,1.00) (24.53,1.09) (24.55,1.18)};
\addplot[black, line width=0.8pt] coordinates {(24.54,0.54) (24.54,1.46)};
\node[anchor=west, font=\scriptsize, inner sep=1.5pt] at (axis cs:100.00,1.00) {24.5};
\addplot[only marks, mark=*, mark size=1.3pt, mark options={fill=brown!60, draw=brown!70!black, line width=0.3pt}] coordinates {(25.30,1.82) (25.40,1.91) (25.31,2.00) (25.51,2.09) (25.56,2.18)};
\addplot[black, line width=0.8pt] coordinates {(25.42,1.54) (25.42,2.46)};
\node[anchor=west, font=\scriptsize, inner sep=1.5pt] at (axis cs:100.00,2.00) {25.4};
\addplot[only marks, mark=*, mark size=1.3pt, mark options={fill=teal!80, draw=teal!80!black, line width=0.3pt}] coordinates {(20.90,2.82) (21.26,2.91) (21.88,3.00) (22.07,3.09) (21.88,3.18)};
\addplot[black, line width=0.8pt] coordinates {(21.60,2.54) (21.60,3.46)};
\node[anchor=west, font=\scriptsize, inner sep=1.5pt] at (axis cs:100.00,3.00) {21.6};
\addplot[only marks, mark=*, mark size=1.3pt, mark options={fill=black!20, draw=black!50, line width=0.3pt}] coordinates {(48.85,3.82) (50.78,3.91) (51.35,4.00) (50.12,4.09) (51.96,4.18)};
\addplot[black, line width=0.8pt] coordinates {(50.61,3.54) (50.61,4.46)};
\node[anchor=west, font=\scriptsize, inner sep=1.5pt] at (axis cs:100.00,4.00) {50.6};
\addplot[only marks, mark=*, mark size=1.3pt, mark options={fill=blue!55, draw=blue!70, line width=0.3pt}] coordinates {(65.83,4.82) (67.25,4.91) (68.17,5.00) (69.94,5.09) (67.57,5.18)};
\addplot[black, line width=0.8pt] coordinates {(67.75,4.54) (67.75,5.46)};
\node[anchor=west, font=\scriptsize, inner sep=1.5pt] at (axis cs:100.00,5.00) {67.8};
\addplot[only marks, mark=*, mark size=1.3pt, mark options={fill=blue!85!black, draw=blue!90!black, line width=0.3pt}] coordinates {(80.64,5.82) (79.97,5.91) (80.10,6.00) (80.26,6.09) (80.45,6.18)};
\addplot[black, line width=0.8pt] coordinates {(80.28,5.54) (80.28,6.46)};
\node[anchor=west, font=\scriptsize, inner sep=1.5pt] at (axis cs:100.00,6.00) {80.3};
\nextgroupplot[title={FFmpeg}, height=2.04cm, ymin=0.45, ymax=6.55, ytick={1,2,3,4,5,6}, yticklabels={}, xlabel={Branch coverage (\%)}, xlabel style={font=\scriptsize}]
\node[anchor=west, font=\scriptsize\itshape, inner sep=1.5pt] at (axis cs:100.00,0.05) {mean};
\draw[gray!55, densely dashed, line width=0.3pt] (axis cs:20,4.50) -- (axis cs:100,4.50);
\addplot[only marks, mark=*, mark size=1.3pt, mark options={fill=brown!25, draw=brown!60!black, line width=0.3pt}] coordinates {(72.06,0.82) (72.12,0.91) (72.11,1.00) (72.02,1.09) (72.06,1.18)};
\addplot[black, line width=0.8pt] coordinates {(72.08,0.54) (72.08,1.46)};
\node[anchor=west, font=\scriptsize, inner sep=1.5pt] at (axis cs:100.00,1.00) {72.1};
\addplot[only marks, mark=*, mark size=1.3pt, mark options={fill=brown!60, draw=brown!70!black, line width=0.3pt}] coordinates {(70.91,1.82) (70.70,1.91) (70.71,2.00) (70.62,2.09) (70.04,2.18)};
\addplot[black, line width=0.8pt] coordinates {(70.60,1.54) (70.60,2.46)};
\node[anchor=west, font=\scriptsize, inner sep=1.5pt] at (axis cs:100.00,2.00) {70.6};
\addplot[only marks, mark=*, mark size=1.3pt, mark options={fill=teal!80, draw=teal!80!black, line width=0.3pt}] coordinates {(67.17,2.82) (70.64,2.91) (66.72,3.00) (69.15,3.09) (64.28,3.18)};
\addplot[black, line width=0.8pt] coordinates {(67.59,2.54) (67.59,3.46)};
\node[anchor=west, font=\scriptsize, inner sep=1.5pt] at (axis cs:100.00,3.00) {67.6};
\addplot[only marks, mark=*, mark size=1.3pt, mark options={fill=black!20, draw=black!50, line width=0.3pt}] coordinates {(74.17,3.82) (73.96,3.91) (74.17,4.00) (73.87,4.09) (73.65,4.18)};
\addplot[black, line width=0.8pt] coordinates {(73.96,3.54) (73.96,4.46)};
\node[anchor=west, font=\scriptsize, inner sep=1.5pt] at (axis cs:100.00,4.00) {74.0};
\addplot[only marks, mark=*, mark size=1.3pt, mark options={fill=blue!55, draw=blue!70, line width=0.3pt}] coordinates {(76.35,4.82) (75.50,4.91) (74.57,5.00) (75.47,5.09) (75.08,5.18)};
\addplot[black, line width=0.8pt] coordinates {(75.39,4.54) (75.39,5.46)};
\node[anchor=west, font=\scriptsize, inner sep=1.5pt] at (axis cs:100.00,5.00) {75.4};
\addplot[only marks, mark=*, mark size=1.3pt, mark options={fill=blue!85!black, draw=blue!90!black, line width=0.3pt}] coordinates {(78.66,5.82) (78.15,5.91) (78.67,6.00) (78.68,6.09) (78.65,6.18)};
\addplot[black, line width=0.8pt] coordinates {(78.56,5.54) (78.56,6.46)};
\node[anchor=west, font=\scriptsize, inner sep=1.5pt] at (axis cs:100.00,6.00) {78.6};
\nextgroupplot[title={ImageMagick}, height=2.04cm, ymin=0.45, ymax=6.55, ytick={1,2,3,4,5,6}, yticklabels={}, xlabel={Branch coverage (\%)}, xlabel style={font=\scriptsize}]
\node[anchor=west, font=\scriptsize\itshape, inner sep=1.5pt] at (axis cs:100.00,0.05) {mean};
\draw[gray!55, densely dashed, line width=0.3pt] (axis cs:20,4.50) -- (axis cs:100,4.50);
\addplot[only marks, mark=*, mark size=1.3pt, mark options={fill=brown!25, draw=brown!60!black, line width=0.3pt}] coordinates {(39.54,0.82) (39.54,0.91) (39.53,1.00) (38.75,1.09) (39.65,1.18)};
\addplot[black, line width=0.8pt] coordinates {(39.40,0.54) (39.40,1.46)};
\node[anchor=west, font=\scriptsize, inner sep=1.5pt] at (axis cs:100.00,1.00) {39.4};
\addplot[only marks, mark=*, mark size=1.3pt, mark options={fill=brown!60, draw=brown!70!black, line width=0.3pt}] coordinates {(43.54,1.82) (44.87,1.91) (43.91,2.00) (45.21,2.09) (45.30,2.18)};
\addplot[black, line width=0.8pt] coordinates {(44.57,1.54) (44.57,2.46)};
\node[anchor=west, font=\scriptsize, inner sep=1.5pt] at (axis cs:100.00,2.00) {44.6};
\addplot[only marks, mark=*, mark size=1.3pt, mark options={fill=teal!80, draw=teal!80!black, line width=0.3pt}] coordinates {(52.16,2.82) (52.14,2.91) (51.92,3.00) (53.23,3.09) (52.61,3.18)};
\addplot[black, line width=0.8pt] coordinates {(52.41,2.54) (52.41,3.46)};
\node[anchor=west, font=\scriptsize, inner sep=1.5pt] at (axis cs:100.00,3.00) {52.4};
\addplot[only marks, mark=*, mark size=1.3pt, mark options={fill=black!20, draw=black!50, line width=0.3pt}] coordinates {(54.07,3.82) (57.68,3.91) (49.45,4.00) (54.13,4.09) (54.65,4.18)};
\addplot[black, line width=0.8pt] coordinates {(54.00,3.54) (54.00,4.46)};
\node[anchor=west, font=\scriptsize, inner sep=1.5pt] at (axis cs:100.00,4.00) {54.0};
\addplot[only marks, mark=*, mark size=1.3pt, mark options={fill=blue!55, draw=blue!70, line width=0.3pt}] coordinates {(80.26,4.82) (78.99,4.91) (80.19,5.00) (74.69,5.09) (74.87,5.18)};
\addplot[black, line width=0.8pt] coordinates {(77.80,4.54) (77.80,5.46)};
\node[anchor=west, font=\scriptsize, inner sep=1.5pt] at (axis cs:100.00,5.00) {77.8};
\addplot[only marks, mark=*, mark size=1.3pt, mark options={fill=blue!85!black, draw=blue!90!black, line width=0.3pt}] coordinates {(87.89,5.82) (85.61,5.91) (86.69,6.00) (86.36,6.09) (87.36,6.18)};
\addplot[black, line width=0.8pt] coordinates {(86.78,5.54) (86.78,6.46)};
\node[anchor=west, font=\scriptsize, inner sep=1.5pt] at (axis cs:100.00,6.00) {86.8};
\end{groupplot}
\end{tikzpicture}
\caption{Branch coverage of each technique in five runs on the six representative modules. Each dot is one run, each tick marks the mean printed at the right, and a dash marks a technique not run on the module.}
\label{fig:rq3-runs}
\end{figure}
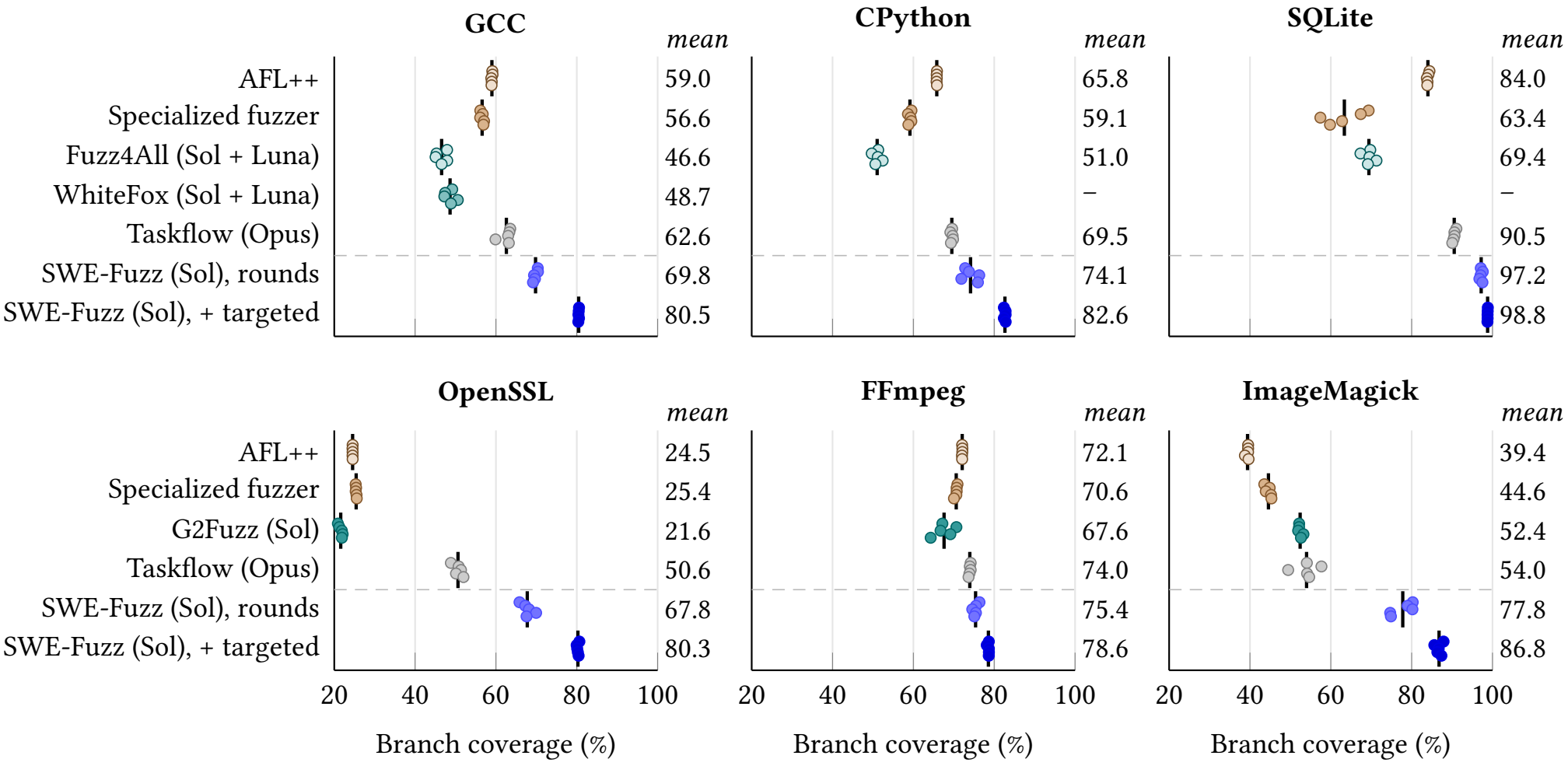

Because fuzzing campaigns and agent sessions are random, we run SWE-Fuzz with Sol and each fuzzer five times on the six representative modules (Figure~\ref{fig:rq3-runs}). Besides adding coverage, the targeted sessions make SWE-Fuzz steadier: across the five runs, the standard deviation falls from at most 2.8 points after the coverage rounds to at most 0.9 after the targeted sessions. Against each fuzzer, a two-sided Mann-Whitney U test compares the five runs of each side on each module. In every comparison, each of SWE-Fuzz's runs covers more than each of the other five. Each test thus gives $p = 0.008$ (below 0.05) and $\hat{A}_{12} = 1.0$, the strongest result possible with five runs. The single runs of RQ1 and RQ2 therefore give the same ranking as five.

\subsubsection{Rounds and Targeted Sessions}
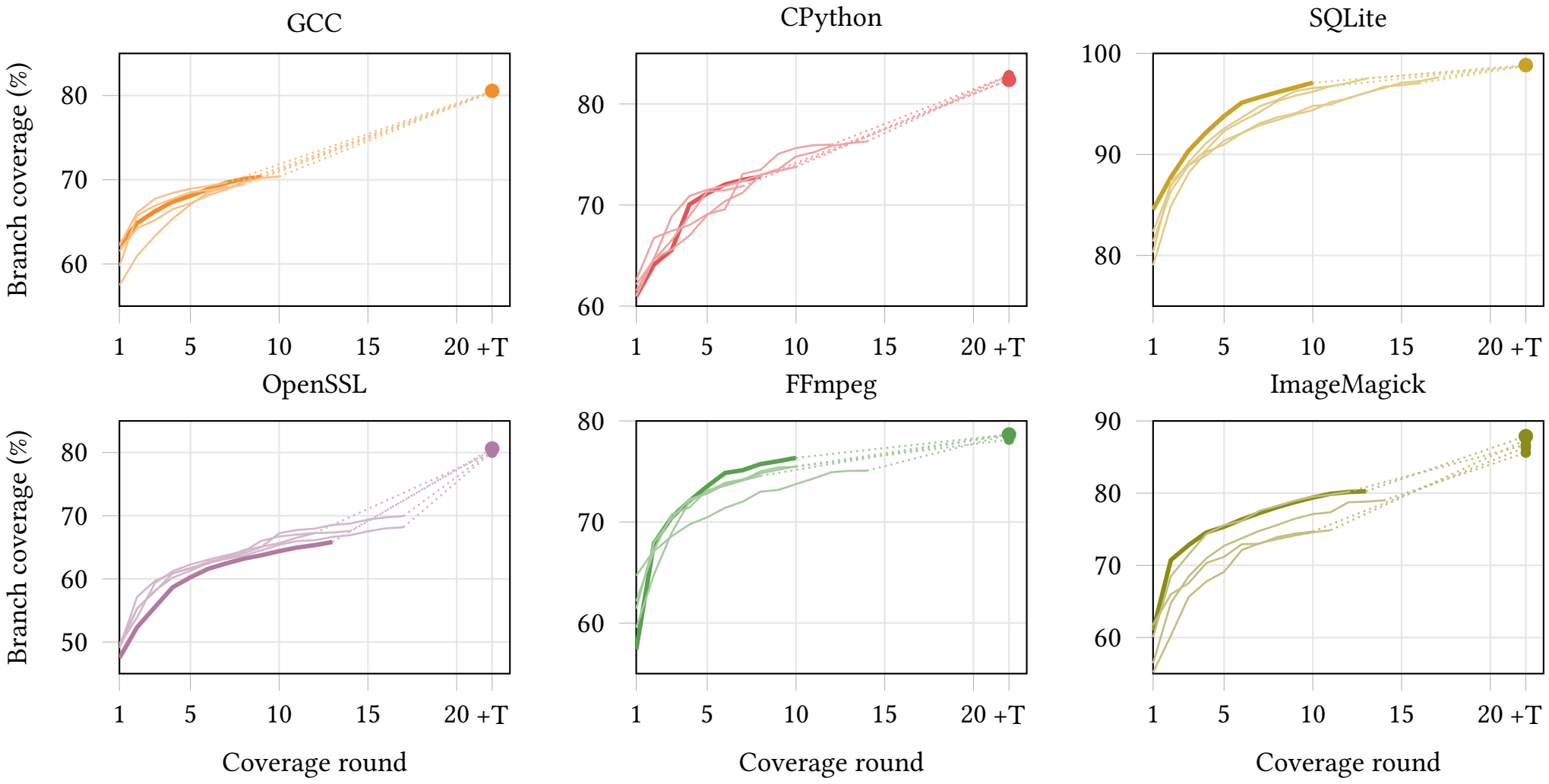
\begin{figure*}[t]
\centering
\definecolor{rqgcc}{HTML}{F28E2B}
\definecolor{rqcpython}{HTML}{E15759}
\definecolor{rqsqlite}{HTML}{C9A227}
\definecolor{rqopenssl}{HTML}{B07AA1}
\definecolor{rqffmpeg}{HTML}{59A14F}
\definecolor{rqimagemagick}{HTML}{8C8C1A}
\begin{tikzpicture}
\begin{groupplot}[group style={group size=3 by 2, horizontal sep=1.1cm, vertical sep=1.0cm},
  scale only axis, width=3.4cm, height=2.2cm, xmin=1, xmax=23, xtick={1,5,10,15,20,22}, xticklabels={1,5,10,15,20,{+T}},
  tick label style={font=\scriptsize}, label style={font=\scriptsize}, title style={font=\scriptsize, yshift=-1ex},
  xmajorgrids, ymajorgrids, grid style={gray!20}, tick align=outside, tick style={gray!60}, xtick pos=bottom, ytick pos=left]
\nextgroupplot[title={GCC}, ymin=55, ymax=85, ylabel={Branch coverage (\%)}]
\addplot[rqgcc, line width=1.1pt] coordinates {(1,62.18) (2,64.85) (3,66.25) (4,67.39) (5,68.08) (6,68.89) (7,69.63) (8,70.09) (9,70.35)};
\addplot[rqgcc!55, densely dotted, line width=0.5pt] coordinates {(9,70.35) (22,80.55)};
\addplot[only marks, rqgcc, mark=*, mark size=1.6pt] coordinates {(22,80.55)};
\addplot[rqgcc!55, line width=0.5pt] coordinates {(1,61.50) (2,64.25) (3,65.19) (4,66.51) (5,67.21) (6,68.16) (7,68.82) (8,69.72) (9,70.20) (10,70.39)};
\addplot[rqgcc!55, densely dotted, line width=0.5pt] coordinates {(10,70.39) (22,80.48)};
\addplot[only marks, rqgcc, mark=*, mark size=1.1pt] coordinates {(22,80.48)};
\addplot[rqgcc!55, line width=0.5pt] coordinates {(1,57.45) (2,60.98) (3,63.32) (4,65.37) (5,67.05) (6,68.54) (7,69.01) (8,69.42)};
\addplot[rqgcc!55, densely dotted, line width=0.5pt] coordinates {(8,69.42) (22,80.41)};
\addplot[only marks, rqgcc, mark=*, mark size=1.1pt] coordinates {(22,80.41)};
\addplot[rqgcc!55, line width=0.5pt] coordinates {(1,62.20) (2,66.11) (3,67.74) (4,68.43) (5,68.93) (6,69.25) (7,69.65)};
\addplot[rqgcc!55, densely dotted, line width=0.5pt] coordinates {(7,69.65) (22,80.54)};
\addplot[only marks, rqgcc, mark=*, mark size=1.1pt] coordinates {(22,80.54)};
\addplot[rqgcc!55, line width=0.5pt] coordinates {(1,59.75) (2,65.76) (3,66.92) (4,67.72) (5,68.52) (6,68.76) (7,69.17)};
\addplot[rqgcc!55, densely dotted, line width=0.5pt] coordinates {(7,69.17) (22,80.38)};
\addplot[only marks, rqgcc, mark=*, mark size=1.1pt] coordinates {(22,80.38)};
\nextgroupplot[title={CPython}, ymin=60, ymax=85]
\addplot[rqcpython, line width=1.1pt] coordinates {(1,60.97) (2,64.11) (3,65.56) (4,70.06) (5,71.15) (6,72.03) (7,72.49) (8,72.81)};
\addplot[rqcpython!55, densely dotted, line width=0.5pt] coordinates {(8,72.81) (22,82.39)};
\addplot[only marks, rqcpython, mark=*, mark size=1.6pt] coordinates {(22,82.39)};
\addplot[rqcpython!55, line width=0.5pt] coordinates {(1,60.97) (2,64.70) (3,65.60) (4,66.99) (5,69.01) (6,70.38) (7,71.22) (8,72.99) (9,73.38) (10,73.76)};
\addplot[rqcpython!55, densely dotted, line width=0.5pt] coordinates {(10,73.76) (22,82.81)};
\addplot[only marks, rqcpython, mark=*, mark size=1.1pt] coordinates {(22,82.81)};
\addplot[rqcpython!55, line width=0.5pt] coordinates {(1,61.52) (2,64.69) (3,68.86) (4,70.89) (5,71.52) (6,71.88) (7,72.38) (8,72.99) (9,73.54) (10,74.80) (11,75.22) (12,75.86) (13,76.12) (14,76.29)};
\addplot[rqcpython!55, densely dotted, line width=0.5pt] coordinates {(14,76.29) (22,82.82)};
\addplot[only marks, rqcpython, mark=*, mark size=1.1pt] coordinates {(22,82.82)};
\addplot[rqcpython!55, line width=0.5pt] coordinates {(1,62.15) (2,64.58) (3,66.52) (4,68.92) (5,71.34) (6,71.46) (7,71.87)};
\addplot[rqcpython!55, densely dotted, line width=0.5pt] coordinates {(7,71.87) (22,82.38)};
\addplot[only marks, rqcpython, mark=*, mark size=1.1pt] coordinates {(22,82.38)};
\addplot[rqcpython!55, line width=0.5pt] coordinates {(1,62.60) (2,66.75) (3,67.44) (4,68.02) (5,69.10) (6,69.58) (7,73.08) (8,73.48) (9,75.06) (10,75.64) (11,75.92) (12,75.97)};
\addplot[rqcpython!55, densely dotted, line width=0.5pt] coordinates {(12,75.97) (22,82.83)};
\addplot[only marks, rqcpython, mark=*, mark size=1.1pt] coordinates {(22,82.83)};
\nextgroupplot[title={SQLite}, ymin=75, ymax=100]
\addplot[rqsqlite, line width=1.1pt] coordinates {(1,84.55) (2,87.75) (3,90.37) (4,92.21) (5,93.80) (6,95.13) (7,95.66) (8,96.16) (9,96.63) (10,97.10)};
\addplot[rqsqlite!55, densely dotted, line width=0.5pt] coordinates {(10,97.10) (22,98.84)};
\addplot[only marks, rqsqlite, mark=*, mark size=1.6pt] coordinates {(22,98.84)};
\addplot[rqsqlite!55, line width=0.5pt] coordinates {(1,80.30) (2,87.36) (3,88.93) (4,89.90) (5,91.38) (6,92.12) (7,93.08) (8,93.68) (9,94.07) (10,94.81) (11,94.93) (12,95.60) (13,96.11) (14,96.58) (15,97.10) (16,97.25) (17,97.60)};
\addplot[rqsqlite!55, densely dotted, line width=0.5pt] coordinates {(17,97.60) (22,98.81)};
\addplot[only marks, rqsqlite, mark=*, mark size=1.1pt] coordinates {(22,98.81)};
\addplot[rqsqlite!55, line width=0.5pt] coordinates {(1,79.03) (2,84.88) (3,88.16) (4,90.25) (5,90.99) (6,92.11) (7,92.89) (8,93.41) (9,93.95) (10,94.39) (11,95.18) (12,95.54) (13,96.10) (14,96.70) (15,96.86) (16,97.05)};
\addplot[rqsqlite!55, densely dotted, line width=0.5pt] coordinates {(16,97.05) (22,98.78)};
\addplot[only marks, rqsqlite, mark=*, mark size=1.1pt] coordinates {(22,98.78)};
\addplot[rqsqlite!55, line width=0.5pt] coordinates {(1,82.37) (2,86.89) (3,89.23) (4,91.14) (5,92.58) (6,93.65) (7,94.77) (8,95.40) (9,96.28) (10,96.57) (11,96.76)};
\addplot[rqsqlite!55, densely dotted, line width=0.5pt] coordinates {(11,96.76) (22,98.79)};
\addplot[only marks, rqsqlite, mark=*, mark size=1.1pt] coordinates {(22,98.79)};
\addplot[rqsqlite!55, line width=0.5pt] coordinates {(1,81.40) (2,86.35) (3,88.92) (4,90.44) (5,92.33) (6,93.30) (7,94.19) (8,95.28) (9,95.81) (10,96.22) (11,96.75) (12,97.08) (13,97.51)};
\addplot[rqsqlite!55, densely dotted, line width=0.5pt] coordinates {(13,97.51) (22,98.75)};
\addplot[only marks, rqsqlite, mark=*, mark size=1.1pt] coordinates {(22,98.75)};
\nextgroupplot[title={OpenSSL}, ymin=45, ymax=85, ylabel={Branch coverage (\%)}, xlabel={Coverage round}]
\addplot[rqopenssl, line width=1.1pt] coordinates {(1,47.48) (2,52.36) (3,55.53) (4,58.67) (5,60.24) (6,61.59) (7,62.44) (8,63.19) (9,63.74) (10,64.39) (11,64.95) (12,65.34) (13,65.83)};
\addplot[rqopenssl!55, densely dotted, line width=0.5pt] coordinates {(13,65.83) (22,80.64)};
\addplot[only marks, rqopenssl, mark=*, mark size=1.6pt] coordinates {(22,80.64)};
\addplot[rqopenssl!55, line width=0.5pt] coordinates {(1,49.57) (2,53.92) (3,59.34) (4,61.22) (5,62.27) (6,63.04) (7,63.72) (8,64.34) (9,66.02) (10,66.71) (11,67.01) (12,67.25)};
\addplot[rqopenssl!55, densely dotted, line width=0.5pt] coordinates {(12,67.25) (22,79.97)};
\addplot[only marks, rqopenssl, mark=*, mark size=1.1pt] coordinates {(22,79.97)};
\addplot[rqopenssl!55, line width=0.5pt] coordinates {(1,49.05) (2,55.31) (3,58.13) (4,60.20) (5,61.29) (6,62.53) (7,63.14) (8,63.67) (9,64.52) (10,65.39) (11,65.98) (12,66.12) (13,66.64) (14,66.91) (15,67.52) (16,68.00) (17,68.17)};
\addplot[rqopenssl!55, densely dotted, line width=0.5pt] coordinates {(17,68.17) (22,80.10)};
\addplot[only marks, rqopenssl, mark=*, mark size=1.1pt] coordinates {(22,80.10)};
\addplot[rqopenssl!55, line width=0.5pt] coordinates {(1,49.08) (2,57.17) (3,59.68) (4,60.87) (5,61.65) (6,62.70) (7,63.32) (8,64.04) (9,65.03) (10,67.23) (11,67.74) (12,67.95) (13,68.55) (14,68.75) (15,69.38) (16,69.73) (17,69.94)};
\addplot[rqopenssl!55, densely dotted, line width=0.5pt] coordinates {(17,69.94) (22,80.26)};
\addplot[only marks, rqopenssl, mark=*, mark size=1.1pt] coordinates {(22,80.26)};
\addplot[rqopenssl!55, line width=0.5pt] coordinates {(1,49.67) (2,55.36) (3,58.02) (4,60.86) (5,61.75) (6,62.39) (7,63.54) (8,64.54) (9,65.08) (10,65.65) (11,66.52) (12,67.23) (13,67.34) (14,67.57)};
\addplot[rqopenssl!55, densely dotted, line width=0.5pt] coordinates {(14,67.57) (22,80.45)};
\addplot[only marks, rqopenssl, mark=*, mark size=1.1pt] coordinates {(22,80.45)};
\nextgroupplot[title={FFmpeg}, ymin=55, ymax=80, xlabel={Coverage round}]
\addplot[rqffmpeg, line width=1.1pt] coordinates {(1,57.39) (2,67.89) (3,70.47) (4,72.09) (5,73.53) (6,74.85) (7,75.13) (8,75.73) (9,76.02) (10,76.35)};
\addplot[rqffmpeg!55, densely dotted, line width=0.5pt] coordinates {(10,76.35) (22,78.66)};
\addplot[only marks, rqffmpeg, mark=*, mark size=1.6pt] coordinates {(22,78.66)};
\addplot[rqffmpeg!55, line width=0.5pt] coordinates {(1,59.55) (2,64.80) (3,68.94) (4,72.05) (5,73.00) (6,73.87) (7,74.22) (8,74.82) (9,75.17) (10,75.50)};
\addplot[rqffmpeg!55, densely dotted, line width=0.5pt] coordinates {(10,75.50) (22,78.15)};
\addplot[only marks, rqffmpeg, mark=*, mark size=1.1pt] coordinates {(22,78.15)};
\addplot[rqffmpeg!55, line width=0.5pt] coordinates {(1,61.41) (2,68.00) (3,70.37) (4,72.27) (5,72.80) (6,73.71) (7,74.12) (8,74.57)};
\addplot[rqffmpeg!55, densely dotted, line width=0.5pt] coordinates {(8,74.57) (22,78.67)};
\addplot[only marks, rqffmpeg, mark=*, mark size=1.1pt] coordinates {(22,78.67)};
\addplot[rqffmpeg!55, line width=0.5pt] coordinates {(1,64.69) (2,67.21) (3,70.76) (4,71.45) (5,73.16) (6,73.57) (7,74.12) (8,75.02) (9,75.40) (10,75.47)};
\addplot[rqffmpeg!55, densely dotted, line width=0.5pt] coordinates {(10,75.47) (22,78.68)};
\addplot[only marks, rqffmpeg, mark=*, mark size=1.1pt] coordinates {(22,78.68)};
\addplot[rqffmpeg!55, line width=0.5pt] coordinates {(1,62.15) (2,67.11) (3,68.60) (4,69.76) (5,70.47) (6,71.40) (7,72.02) (8,73.00) (9,73.17) (10,73.75) (11,74.31) (12,74.93) (13,75.06) (14,75.08)};
\addplot[rqffmpeg!55, densely dotted, line width=0.5pt] coordinates {(14,75.08) (22,78.65)};
\addplot[only marks, rqffmpeg, mark=*, mark size=1.1pt] coordinates {(22,78.65)};
\nextgroupplot[title={ImageMagick}, ymin=55, ymax=90, xlabel={Coverage round}]
\addplot[rqimagemagick, line width=1.1pt] coordinates {(1,60.98) (2,70.72) (3,72.80) (4,74.55) (5,75.34) (6,76.36) (7,77.25) (8,78.06) (9,78.76) (10,79.38) (11,79.91) (12,80.16) (13,80.26)};
\addplot[rqimagemagick!55, densely dotted, line width=0.5pt] coordinates {(13,80.26) (22,87.89)};
\addplot[only marks, rqimagemagick, mark=*, mark size=1.6pt] coordinates {(22,87.89)};
\addplot[rqimagemagick!55, line width=0.5pt] coordinates {(1,56.44) (2,64.78) (3,68.45) (4,70.96) (5,72.70) (6,73.76) (7,74.78) (8,75.59) (9,76.47) (10,77.10) (11,77.35) (12,78.74) (13,78.82) (14,78.99)};
\addplot[rqimagemagick!55, densely dotted, line width=0.5pt] coordinates {(14,78.99) (22,85.61)};
\addplot[only marks, rqimagemagick, mark=*, mark size=1.1pt] coordinates {(22,85.61)};
\addplot[rqimagemagick!55, line width=0.5pt] coordinates {(1,60.04) (2,68.49) (3,71.48) (4,74.33) (5,75.56) (6,76.18) (7,77.56) (8,78.22) (9,78.95) (10,79.50) (11,79.79) (12,80.19)};
\addplot[rqimagemagick!55, densely dotted, line width=0.5pt] coordinates {(12,80.19) (22,86.69)};
\addplot[only marks, rqimagemagick, mark=*, mark size=1.1pt] coordinates {(22,86.69)};
\addplot[rqimagemagick!55, line width=0.5pt] coordinates {(1,61.72) (2,65.99) (3,67.52) (4,70.32) (5,71.17) (6,72.93) (7,72.99) (8,73.92) (9,74.38) (10,74.69)};
\addplot[rqimagemagick!55, densely dotted, line width=0.5pt] coordinates {(10,74.69) (22,86.36)};
\addplot[only marks, rqimagemagick, mark=*, mark size=1.1pt] coordinates {(22,86.36)};
\addplot[rqimagemagick!55, line width=0.5pt] coordinates {(1,55.18) (2,60.24) (3,65.61) (4,67.76) (5,69.10) (6,72.12) (7,73.06) (8,73.64) (9,74.14) (10,74.58) (11,74.87)};
\addplot[rqimagemagick!55, densely dotted, line width=0.5pt] coordinates {(11,74.87) (22,87.36)};
\addplot[only marks, rqimagemagick, mark=*, mark size=1.1pt] coordinates {(22,87.36)};
\end{groupplot}
\end{tikzpicture}
\caption{Branch coverage after each coverage round in SWE-Fuzz's five runs with Sol. The thick line is run~1, the run in Tables~\ref{tab:rq1} and~\ref{tab:rq2}, and +T shows each run after its targeted sessions.}
\label{fig:rq2-runs}\label{fig:rq1-trend}
\vspace{-4pt}
\end{figure*}

Figure~\ref{fig:rq2-runs} traces each of SWE-Fuzz's five runs with Sol through its stages. Most of SWE-Fuzz's coverage comes early. Over the five runs on the six representative modules, the first coverage round alone takes on average 80.5\% of the branches that all the rounds take. The gains then shrink until the stop rule ends them after 7 to 17 rounds, so the cap of 20 never cuts a run short. Aimed at the branches the rounds still miss, the targeted sessions raise each module's coverage by 1.6 to 12.5 points on average. On RQ1's 12 modules the pattern is the same: the first round takes 79.0\%, and the longest run stops after 19 rounds.

\subsubsection{Coding Agents}
\begin{table}[t]
  \caption{The eight agents in SWE-Fuzz's coverage rounds on the six representative modules.}
  \label{tab:rq2-agents}
  \centering
  \footnotesize
  \setlength{\tabcolsep}{3.5pt}
  \begin{tabular}{lrrrrrrr}
    \toprule
     & \multicolumn{2}{c}{Result} & \multicolumn{5}{c}{How it works} \\
    \cmidrule(lr){2-3}\cmidrule(lr){4-8}
    Agent & \makecell[b]{Coverage\\(\%)} & \makecell[b]{Cost\\(\$)} & \makecell[b]{Tool calls\\/ round} & Tests & \makecell[b]{\texttt{coverage-}\\\texttt{gaps}\\/ round} & \makecell[b]{\texttt{input-}\\\texttt{coverage}\\/ round} & \makecell[b]{Literal\\inputs\\(\%)} \\
    \midrule
    Sol & 74.1 & 126.08 & 92.4 & 1,552 & 6.9 & 12.6 & 40.6 \\
    Opus & 74.1 & 259.45 & 93.6 & 1,682 & 6.8 & 22.6 & 47.7 \\
    Sonnet & 73.6 & 167.67 & 84.5 & 1,681 & 8.8 & 18.3 & 46.5 \\
    Kimi & 60.3 & 258.99 & 97.7 & 3,737 & 2.2 & 6.9 & 64.3 \\
    MiniMax & 57.7 & 48.50 & 99.1 & 6,102 & 2.4 & 7.1 & 85.5 \\
    Grok & 52.3 & 141.06 & 94.4 & 788 & 1.2 & 2.7 & 71.6 \\
    GLM & 47.3 & 124.08 & 98.4 & 1,249 & 1.8 & 22.9 & 74.9 \\
    Luna & 39.2 & 1.12 & 29.3 & 311 & 4.5 & 2.5 & 83.3 \\
    \bottomrule
  \end{tabular}
\end{table}

\parshape 12 0pt \linewidth 0pt \linewidth 0pt \linewidth 0pt \linewidth 0pt \linewidth 0pt \linewidth 0pt \linewidth 0pt \linewidth 0pt \linewidth 0pt \linewidth 0pt \linewidth 0pt 0.49\linewidth
Table~\ref{tab:rq2-agents} gives each of the eight agents' coverage and cost on the six modules. It also shows how each agent works: how often it runs the feedback tools and what share of its tests spell out their inputs. SWE-Fuzz does not depend on one particular agent, because it covers about the same with three of the eight (73.6\% to 74.1\%).
 Sol, Opus and Sonnet lead, each on two of the six modules. Of these,
Sol costs the least. The leaders largely
take the same branches, since at least 93\% of the branches that each one takes are also taken by the other two. Beyond that shared core, each leader reaches code the other two miss. On CPython, for example, Sol takes 1,320 branches (5.2\% of the module) that neither Opus nor Sonnet takes. Opus
covers the most on SQLite and OpenSSL, where a branch may need one exact query or certificate. Sonnet writes the
most scripts that generate tests, which works well for GCC.
The other five fall far behind. Kimi, MiniMax, Grok and GLM stay at 47.3\% to 60.3\% and below all of the leaders
on every module. These four spell
out by hand the inputs of 64\% to 86\% of their tests, while the leaders let code build or vary more than half of
theirs. A higher cost does not buy coverage: Kimi costs as much as Opus yet covers only 60.3\%. Luna comes last and on average ends each round on its own after only 29 of the 100 tool calls that a round allows.

\subsubsection{Feedback Tools}
\begin{wrapfigure}[8]{r}{0.47\linewidth}
\centering
\vspace{-8.2\baselineskip}
\begin{tikzpicture}
\begin{axis}[xbar, bar width=3.6pt, scale only axis, width=3.9cm, height=3.8cm, xmin=40, xmax=100, clip=false,
  xtick={40,60,80,100}, xmajorgrids, grid style={gray!20}, axis x line*=bottom, axis y line*=left, ytick style={draw=none},
  tick label style={font=\scriptsize},
  symbolic y coords={OpenSSL,ImageMagick,FFmpeg,GCC,CPython,SQLite}, ytick=data, enlarge y limits=0.12,
  legend style={at={(0.36,1.02)}, anchor=south, legend columns=3, draw=none, font=\scriptsize, /tikz/every even column/.append style={column sep=3pt}},
  legend cell align=left, area legend,
  every node near coord/.append style={font=\tiny, text=black, anchor=west, inner sep=1pt, xshift=2.4pt,
    /pgf/number format/.cd, fixed, fixed zerofill, precision=1}]
\addplot+[bar shift=5.0pt, fill=blue!55, draw=blue!70, nodes near coords, point meta=explicit]
  coordinates {(97.10,SQLite) [97.1] (72.81,CPython) [72.8] (70.35,GCC) [70.4] (76.35,FFmpeg) [76.3]
               (80.26,ImageMagick) [80.3] (65.83,OpenSSL) [65.8]};
\addplot+[bar shift=0pt, fill=orange!60, draw=orange!80!black, nodes near coords]
  coordinates {(91.68,SQLite) (68.40,CPython) (66.90,GCC) (71.01,FFmpeg) (75.58,ImageMagick) (63.71,OpenSSL)};
\addplot+[bar shift=-5.0pt, fill=black!20, draw=black!50, nodes near coords, point meta=explicit]
  coordinates {(91.06,SQLite) [91.1] (69.59,CPython) [69.6] (63.53,GCC) [63.5] (74.17,FFmpeg) [74.2]
               (54.07,ImageMagick) [54.1] (48.85,OpenSSL) [48.8]};
\legend{Feedback, No feedback, Taskflow}
\end{axis}
\end{tikzpicture}
\vspace{-0.6\baselineskip}
\caption{Branch coverage (\%) of Sol's coverage rounds with and without feedback tools, beside Taskflow.}
\label{fig:rq3-nofeedback}
\vspace{-0.8\baselineskip}
\end{wrapfigure}
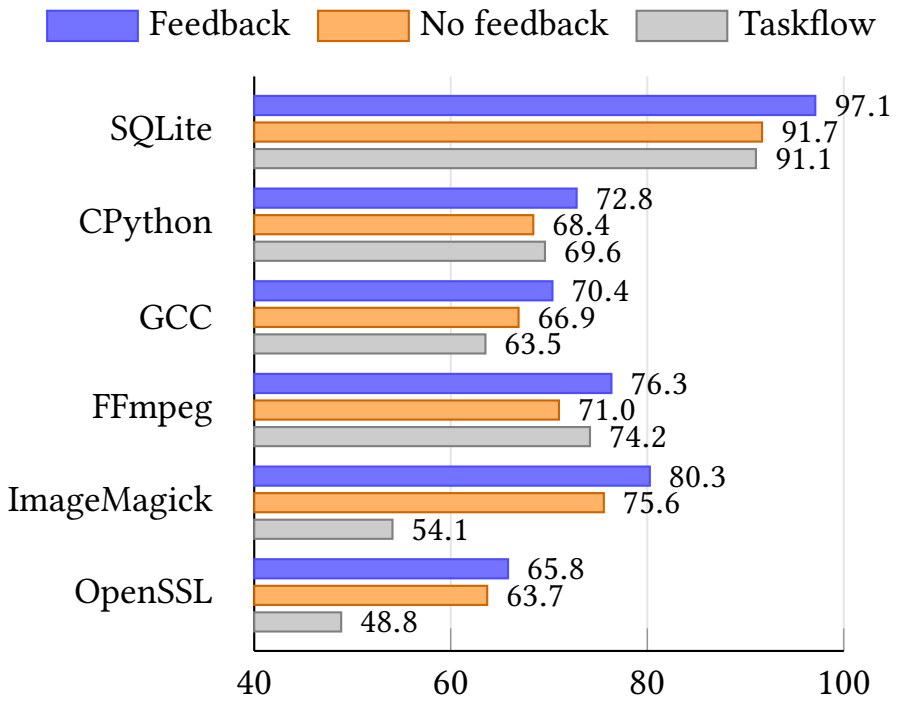
As shown in Table~\ref{tab:rq2-agents}, the agents with the highest coverage run the feedback tools often and use both of them, \covtool for the whole suite's missed branches and \probetool for the branches one input takes. The three leaders run the two tools 19.5 to 29.4 times a round in all, while four of the other five run them 9.5 times or fewer. GLM is the exception: it runs them 24.7 times a round, as often as the leaders, yet covers only 47.3\% because almost all its calls check single inputs. It measures the whole suite only 1.8 times a round, against 6.8 to 8.8 for the leaders. Luna uses about a quarter of its tool calls for feedback (7.1 of 29.3), a share like the leaders' (21 to 32\%). But its rounds end early, so its suites hold the fewest tests (311).

To see what the tools add, we also ran SWE-Fuzz's coverage rounds with Sol without them, retaining the branch-coverage objective in the prompt and the same rounds and stop rule. Figure~\ref{fig:rq3-nofeedback} sets this run beside the run with the tools and Taskflow, the strongest baseline in RQ2. SWE-Fuzz's branch coverage is then 2.1--5.4 points below the run with feedback, 4.2 points lower on average. Coverage stays high even without feedback tools because Sol reads more of the source instead (54\% of its calls against 41\%) and writes tests for the branches it finds there.

\rqsummary{3}{SWE-Fuzz's lead over every fuzzer holds in all five repeated runs. The targeted sessions and the feedback tools each help increase coverage. The choice of agent matters: the three leading models (Sol, Opus and Sonnet) substantially outperform the other five.}

\subsection{\texorpdfstring{\rqref{4}: Scaling to Whole Programs}{RQ4: Scaling to Whole Programs}}
\label{sec:rq-whole}
\begin{table}[t]
  \caption{Branch coverage (\%) of the six whole programs, the highest in bold, with a dash where GCC has no OSS-Fuzz corpus. SWE-Fuzz runs three coverage rounds per module through the command line only, and the baselines run as in Table~\ref{tab:rq1}. The last column is SWE-Fuzz's cost at list price.}
  \label{tab:whole}
  \centering
  \footnotesize
  \setlength{\tabcolsep}{4pt}
  \begin{tabular}{lrrrrrrr}
    \toprule
    Program & Branches & Modules & \makecell[b]{\\Developer\\tests} & \makecell[b]{OSS-Fuzz\\corpus} & \makecell[b]{Both\\combined} & SWE-Fuzz & \makecell[b]{Cost\\(\$)} \\
    \midrule
    SQLite & 52,060 & 8 & 81.9 & 51.3 & 83.7 & \textbf{85.8} & 42 \\
    CPython & 166,567 & 11 & 67.4 & 28.8 & 69.0 & \textbf{72.0} & 56 \\
    GCC & 1,519,911 & 68 & 46.4 & -- & 46.4 & \textbf{62.7} & 378 \\
    FFmpeg & 464,062 & 49 & 45.9 & 52.9 & 63.7 & \textbf{71.0} & 276 \\
    ImageMagick & 168,452 & 15 & 18.4 & 25.7 & 33.0 & \textbf{70.5} & 75 \\
    OpenSSL & 154,068 & 13 & 58.8 & 28.1 & \textbf{61.1} & 57.4 & 78 \\
    \midrule
    All 6 & 2,525,120 & 164 & 47.3 & 40.4 & 51.8 & \textbf{65.5} & 905 \\
    \bottomrule
  \end{tabular}
\vspace{-4pt}%
\end{table}
With only three coverage rounds per module, SWE-Fuzz covers 65.5\% of the six whole programs' branches (Table~\ref{tab:whole}). The developer tests alone cover 47.3\%, 18.2 points less than SWE-Fuzz. Combined with the OSS-Fuzz corpus, they come to 51.8\% (49.3\% through the command line), still 13.7 points less. Per program, it covers more than the two combined on five of the six. The exception is OpenSSL, where many developer tests are unit tests that call the library directly. Through the command line alone, the two cover 41.8\% of OpenSSL against 57.4\% for SWE-Fuzz. Over all six programs, 458,611 branches are reached only by SWE-Fuzz, while the two together reach 113,876 that it misses. SWE-Fuzz thus reaches much code that developer tests and fuzzing corpora never run.

To compare with RQ1's per-module means, we average SWE-Fuzz's coverage over the six programs: it rises from 62.2\% after the first round to 67.5\% after the second and 69.9\%
after the third. On RQ1's 12 modules, the mean per module after the same three rounds is 62.7\%, 69.1\% and 71.8\%. There, the rounds after the third add another 7.4 points before the stop rule ends them. Whole programs thus follow the same trend, which suggests
that more rounds would raise their coverage further. As for cost, the three rounds come to \$905 in all at list price, growing roughly with the number of modules from \$42 for SQLite to \$378 for GCC. GCC shows the scale best. \emph{It is the largest program, with 68 modules and 1.5 million branches. Its C and C++ tests come from more than 1,100 authors and over 50,000 commits since 1997. Yet in 244 CPU hours, three rounds per module of SWE-Fuzz cover 62.7\% of it against 46.4\% for these tests!}

\rqsummary{4}{SWE-Fuzz scales to whole programs: three rounds per module already cover 65.5\% of the programs' branches, against 47.3\% for the developer tests and 51.8\% with the OSS-Fuzz corpus added. Running the rounds for more iterations is likely to raise this further.}

\subsection{\texorpdfstring{\rqref{5}: Real Bugs}{RQ5: Real Bugs}}
\label{sec:rq6}
Our bug-finding campaign runs SWE-Fuzz on programs that offer checking builds and whose projects accept tool-assisted reports. RQ5 counts the bugs over the 25 of them that received our reports, listed in Table~\ref{tab:rq6-other} with the commands we ran and each program's size in C/C++ code lines (LOC). Over the 25 programs, we replay 1,221,830 runs from the agents' final suites and from the failing runs and sweeps recovered from their transcripts. Of these, 501,765 fail, and they fall into 18,550 groups by message and failure site. Triage sessions check 10,347 of the groups and mark 1,736 as real. Since one bug often fails with several messages or at several sites, these groups merge into 580 root causes after our review. We count 339 of them as previously unknown: at our check, each still failed on the latest upstream version and no upstream issue described it. Crashes and internal compiler errors are the most common kind (157), followed by wrong results (81). Among the rest, 35 failures show only through an assertion, 21 only through a sanitizer and 17 are hangs. For the other 28, the records do not settle the kind.

\begin{table}[t]
  \caption{Previously unknown bugs per program and our reports of them. Bold marks the ten programs that contain one of our 12 core modules (curl and Git received no reports).}
  \label{tab:rq6-other}
  \centering
  \footnotesize
  \setlength{\tabcolsep}{4pt}
  \begin{tabular}{lllrrrrr}
    \toprule
     & & & & & \multicolumn{3}{c}{Our reports} \\
    \cmidrule(lr){6-8}
    Program & Domain & Command & LOC & \makecell[b]{Previously\\unknown} & Reported & Confirmed & Fixed \\
    \midrule
    \textbf{LLVM} & compiler & \texttt{llc, opt} & 2,654k & 87 & 26 & 24 & 14 \\
    \textbf{PHP} & interpreter & \texttt{php} & 1,745k & 41 & 19 & 19 & 18 \\
    Icarus Verilog & Verilog compiler & \texttt{iverilog} & 184k & 31 & 5 & 5 & 3 \\
    Binaryen & WebAssembly compiler & \texttt{wasm-opt} & 212k & 26 & 3 & 3 & 3 \\
    \textbf{OpenSSL} & crypto library & \texttt{openssl} & 516k & 24 & 7 & 6 & 3 \\
    \textbf{GCC} & compiler & \texttt{cc1} & 2,764k & 17 & 10 & 9 & 7 \\
    \textbf{ImageMagick} & image processing & \texttt{magick} & 396k & 16 & 7 & 7 & 7 \\
    \textbf{CPython} & interpreter & \texttt{python} & 837k & 15 & 3 & 3 & 1 \\
    \textbf{Wireshark} & packet analyzer & \texttt{tshark} & 5,119k & 11 & 3 & 3 & 3 \\
    NVC & VHDL compiler & \texttt{nvc} & 157k & 9 & 1 & 1 & 1 \\
    SPIRV-Tools & shader compiler tools & \texttt{spirv-opt} & 152k & 8 & 3 & 3 & 3 \\
    Verilator & Verilog compiler & \texttt{verilator} & 205k & 7 & 4 & 4 & 4 \\
    radare2 & reverse engineering & \texttt{rabin2} & 915k & 6 & 4 & 4 & 4 \\
    GPAC & multimedia framework & \texttt{MP4Box} & 779k & 5 & 3 & 3 & 3 \\
    LibreDWG & CAD file library & \texttt{dwgwrite} & 795k & 5 & 3 & 3 & 3 \\
    Trealla Prolog & Prolog interpreter & \texttt{tpl} & 67k & 5 & 5 & 5 & 5 \\
    cvc5 & SMT solver & \texttt{cvc5} & 367k & 4 & 3 & 2 & 2 \\
    Neovim & text editor & \texttt{nvim} & 282k & 4 & 3 & 3 & 1 \\
    \textbf{SQLite} & database & \texttt{sqlite3} & 302k & 4 & 3 & 3 & 3 \\
    \textbf{FFmpeg} & media & \texttt{ffmpeg} & 1,397k & 3 & 2 & 2 & 2 \\
    jq & JSON processor & \texttt{jq} & 35k & 3 & 3 & 3 & 3 \\
    Vim & text editor & \texttt{vim} & 465k & 3 & 3 & 3 & 1 \\
    Csound & audio language & \texttt{csound} & 253k & 2 & 1 & 1 & 1 \\
    \textbf{nginx} & web server & \texttt{nginx} & 184k & 2 & 1 & 0 & 0 \\
    GAP & computer algebra & \texttt{gap} & 264k & 1 & 1 & 1 & 1 \\
    \midrule
    All 25 & & & 21,047k & 339 & 126 & 120 & 96 \\
    \bottomrule
  \end{tabular}
\end{table}

Nearly three quarters of the bugs (246 of 339) come from the compilers and interpreters in Table~\ref{tab:rq6-other}, led by LLVM (87) and PHP (41). These programs assert their invariants in checking builds, so a wrong internal state stops the run instead of passing unnoticed. To cover more branches, the agents' runs put them into rare states such as a nearly full JIT buffer, an x86 target without SSE2 or a compiler that runs out of memory. The programs' own checks then turn these faults into failures.

 Bugs appear both in the tests the agents keep and in the runs they discard, but mostly in the discarded runs. Each session keeps only the tests that pass, and 216 of the 339 bugs appear only in the runs it discards, so replaying the final suites alone would miss most of them. For example, in a targeted session on GCC's vectorizer, inputs that Sol wrote crashed the compiler. Sol's next message mentioned this only in passing (the inputs ``hit compiler crashes in some SIMD configurations''), and the session went on with its targets without keeping a test. The failing runs recovered from the session's transcript include this crash, which GCC's maintainers have since confirmed.

At the time of writing, we have reported 126 of the 339 bugs upstream one by one, and maintainers have already confirmed 120 and fixed 96. The other six are still open, none rejected.

\rqsummary{5}{Replaying SWE-Fuzz's runs on checking builds exposes 339 previously unknown bugs in 25 programs, most of them only in runs the agents discarded. Of our 126 reports, maintainers have confirmed 120 and fixed 96.}

\section{Threats to Validity}\label{sec:threats}
\emph{Internal Validity}. An agent rewarded for coverage may take a shortcut, such as copying the developer tests. To mitigate this threat, each session runs in a fresh container without those tests, the version history or any network beyond the model. A related threat is that the 12 programs are public and mature, so LLMs may have seen their code and tests during training~\cite{sallou2024}. No study of current LLMs on widely used programs can rule out such exposure. The LLM-based fuzzers and Taskflow could benefit from it as well, yet they greatly underperform SWE-Fuzz with the same models on every module. Moreover, SWE-Fuzz reaches 21,652 branches that no baseline takes through the command line, and its runs expose 339 previously unknown bugs. These results suggest that its coverage does not simply come from memorized tests. Lastly, since fuzzers and agents can be nondeterministic, their effectiveness may vary across runs. To mitigate this threat, we run SWE-Fuzz and every fuzzer five times on the six representative modules, as is common in fuzzing evaluations~\cite{klees2018,schloegel2024sok}.

\noindent\emph{External Validity}. The main external threat is our evaluation targets: our findings may not generalize beyond the systems we studied and their core modules. To mitigate this threat, we include 12 core modules of large-scale critical C/C++ programs from diverse domains that human testers and fuzzers have worked on for years. Moreover, we run SWE-Fuzz on the six whole programs that contain the representative modules, cut into functionally related modules. Other systems, modules and languages would show how far these results carry.

\section{Conclusion}
\label{sec:conclusion}
We presented SWE-Fuzz, which turns a general coding agent into a coverage-guided fuzzer and replays its runs on checking builds to find real bugs. Our study on core modules of real-world software systems showed that SWE-Fuzz substantially outperforms all baselines, including developer tests accumulated over years and state-of-the-art traditional, LLM-based, and agentic fuzzers. Moreover, we investigated the impact of various experimental factors and demonstrated SWE-Fuzz's advantage on whole programs with up to millions of lines of code. Replaying SWE-Fuzz's runs on 25 important software systems exposed 339 previously unknown bugs. Of the 126 we reported, maintainers have confirmed 120 and fixed 96. With only a coverage goal, strong coding agents are thus already capable autonomous software fuzzers.

\section*{Data Availability}
The artifact at \url{https://github.com/ise-uiuc/SWE-Fuzz} holds SWE-Fuzz with its prompts, the final suites, and the tables
behind each result with the scripts that reprint them. It also lists every bug report we filed, with its tracker link and status.

\bibliographystyle{ACM-Reference-Format}
\bibliography{references}

\end{document}